\documentclass{article}

\usepackage{jheppub}

\usepackage{amsmath}
\usepackage{amssymb}

\usepackage{hyperref}
\usepackage{asymptote}
\usepackage{graphicx,subcaption}
\usepackage{todonotes}

\title{Residues on Permanent Pinches: Examples and Applications}
\author{Cristian~Vergu${}^{1}$,}%
\author{Shun-Qing Zhang${}^{1,2}$}%
\emailAdd{cvergu@mpp.mpg.de}
\emailAdd{sqzhang@psu.edu}
\affiliation{\small $^{1}$ Max-Planck-Institut f\"ur Physik, \\ Werner-Heisenberg-Institut,\\ Boltzmannstr.~8, 85748 Garching, Germany}
\affiliation{\small $^{2}$ 
Institute for Gravitation and the Cosmos, Department of Physics,
Pennsylvania State University, University Park, PA 16802, USA}

\abstract{We present a few regulator and scheme-independent calculations of leading (and some subleading) infrared divergences of Feynman integrals following a prescription we introduced in a previous paper arXiv:2609.02300, which involves integrating residues along desingularizations of permanent pinch kinematics.  In particular, we show that the leading infrared divergence arising in a two-loop non-planar contribution to a form factor can be written as an integral over a middle-dimensional cycle in $X = \mathbb{P}\Bigl(\mathcal{O}_{\mathbb{P}^1 \times \mathbb{P}^1 \times \mathbb{P}^1 \times \mathbb{P}^1}(1, 1, 0, 0) \oplus \mathcal{O}_{\mathbb{P}^1 \times \mathbb{P}^1 \times \mathbb{P}^1 \times \mathbb{P}^1}(0, 0, 1, 1)\Bigr)$ minus a union of four hypersurfaces.  This space includes the product of exceptional divisors obtained by blowing up the singular locus of soft massless particles.  We also analyze several singularities arising in collinear configurations and obtain an example of an elliptic and a K3 infrared divergence (for a K3 surface which is elliptically fibered in two different ways).  In a few cases the residue along the desingularization variety vanishes, which turns out to correspond to polylogarithmic weight drop.  In some examples we obtain simpler expressions than those previously published.  \emph{En passant}, we find new letters for the three-loop five-point non-planar symbol alphabet.}
\preprint{MPP-2026-224}

\begin{document}

\maketitle

\section{Introduction}
\label{sec:intro}

Infrared divergences are ubiquitous in computations of Feynman integrals of phenomenologically relevant processes.  The most popular regularization scheme for such integrals is dimensional regularization~\cite{tHooft:1972fi, Bollini:1972ui} (with its variants~\cite{Bern:1991aq, Bern:2002zk}, see also ref.~\cite{Gnendiger:2017pys} for a review).  Despite its popularity, dimensional regularization has a number of shortcomings including an awkward treatment of chiral fermions~\cite{Breitenlohner:1977hr, Jegerlehner:2000dz} and an incompatibility with supersymmetry~\cite{Siegel:1979wq, Siegel:1980qs}.  This becomes even more bothersome in $\mathcal{N} = 4$ theory which is part of a number of dualities such as AdS/CFT~\cite{Maldacena:1997re}, the duality with a holomorphic Chern-Simons theory~\cite{Witten:2003nn} or hidden symmetries such as dual (super)-conformal~\cite{Drummond:2008vq} or Yangian symmetry~\cite{Drummond:2009fd}.  It then becomes a real challenge to match quantities between dual sides or understand the anomalies of the hidden symmetries since dimensional regularization explicitly breaks a large number of them.  For example, in ref.~\cite{Alday:2012hy} an AdS analog of dimensional regularization was devised to match with the analog in gauge theory.  A few other approaches to regularization have been put forward, see refs.~\cite{Alday:2009zm, Bourjaily:2013mma, Fazio:2014xea}.

A dimensionally-regularized integral has, from a mathematical point of view, a rather different structure from the purely algebraic integrals in the non-regularized case.  Whereas there is an extensive body of work on the mathematical theory of integrals of algebraic differentials (see ref.~\cite{KontsevichZagier:Periods} for a more detailed presentation), much less is known about the non-algebraic deformations which occur in the study of dimensionally regulated integrals.  Still, this problem has received attention recently under the name ``Mellin motives'' by Brown, Dupont, Fres\'an and Tapu\v skovi\' c (see refs.~\cite{BrownDupont:Lauricella, Dupont:MellinTalk, BDFT:KIT2023}).  This was inspired by the observation that dimensionally regularized integrals can be given a coaction in some cases (see refs.~\cite{Abreu:2017enx, Abreu:2021vhb}) and the conjecture (by the same authors) that this should be true in general.

In ref.~\cite{Corradini:2026lki}, we proposed a framework for understanding (at least) the leading infrared singularities in terms of certain residues along desingularizations of permanent pinch kinematic configurations.  It has long been understood that singularities arise from certain collinear and soft configurations.  The singularities they produce are of the same type as Landau singularities, with the distinguishing feature that divergences occur for \emph{all} values of the kinematics.

We showed that, in a few nontrivial examples, one can reproduce the leading (the coefficient of the highest order pole in $\epsilon$) divergence by integrating a residue form along some domains.  The residue form is obtained by taking iterated residues in a number of hypersurfaces, perhaps after blow-ups to resolve their singularities.  If this conjecture holds, it implies that, at least for the leading infrared singularities, one should not need the full machinery of Mellin motives.

Related parametric approaches organize leading divergences through tropical geometry, separating divergent-scale factors from remaining kinematic integrals~\cite{Arkani-Hamed:2022cqe}, and construct local subtraction schemes for Laurent expansions~\cite{Salvatori:2024nva}.  The on-shell expansion also connects momentum-space soft and collinear configurations to Landau equations and Newton polytopes~\cite{Gardi:2022khw}.  Our emphasis is instead on the residue and integration over momentum fractions associated with these pinch configurations, making the analytic structure of the remaining integrals explicit (and simplified).

As we briefly mentioned in ref.~\cite{Corradini:2026lki}, this approach should work for ultraviolet divergences as well.  One can extract physical quantities such as anomalous dimensions from ultraviolet-divergent integrals.  In general one has to consider combinations of such integrals for which leading divergences cancel (for example when taking the logarithm of a perturbative expansion as in recent work~\cite{Arkani-Hamed:2021iya,Brown:2023Loops,Dixon:2026ipt} on negative geometries).  In practice many orders in $\epsilon^{-n}$ cancel and only the leading orders of the linear combination have a scheme-independent meaning.  One can then hope to compute these by the methods of ref.~\cite{Corradini:2026lki}.

This paper presents additional calculations supporting the claims of ref.~\cite{Corradini:2026lki}.  In sec.~\ref{sec:tadpole-residue} we consider a few soft infrared singularities.  At first, we consider a one-loop integral which arises in form factor computations and we reduce the calculation of its infrared divergence to an integral over a two-sphere (which roughly speaking parameterizes the ``direction'' of the soft particle).  This integral is equal to a bubble integral in two dimensions.  We next consider a more complicated example of a non-planar two-loop contribution to the same process.  Here, we end up with an integral over a product of two two-spheres, one for each soft particle but also over a ratio of their energies.  This produces a non-trivial weight three function.

In sec.~\ref{sec:collinear-pinches} we study a non-planar two-loop five-point integral computed in ref.~\cite{Chicherin:2017dob}.  This integral has three different collinear permanent pinches, each making a contribution to the leading infrared divergence.  Curiously, it turns out that all these contributions are in fact equal.  We also study a variant of this integral (which to our knowledge has not been computed analytically yet) where some of these permanent pinches are eliminated by making some external momenta massive.  In that case, we can write the leading infrared divergence as a one-fold integral of a four-mass box integral depending on a parameter (which is the splitting ratio of the collinear momenta).  This turns out to be an elliptic integral and we confirm that it matches the numerical value of the integral at a few kinematic points.
%
In sec.~\ref{sec:a-dilog-integral} 
show that the three collinear pinch contributions to the massless
two-loop five-point integral considered in ref.~\cite{Chicherin:2017dob}
are equal using dilogarithm identities on the pinch kinematics. In sec.~\ref{sec:explicit-calculations} we study nested
collinear pinches of two- and three-loop integrals and show how a
vanishing maximal pinch residue can lead to a weight drop.

In sec.~\ref{sec:new-pentagon-letters} we consider two permanent pinches of five-point three-loop non-planar integrals.  They lead to weight three integrals which contain square root singularities which have not appeared before and which are sometimes missed by automated searches with computer algebra packages built to find them.  So our method can predict new candidate letters without the need to perform expensive integral reductions.

In sec.~\ref{sec:general-properties} we give a few properties of Grothendieck residues, which we then use for the computation of the residue of the Landshoff permanent pinch.  Somewhat unexpectedly, it turns out that this residue vanishes.  An explicit calculation reveals that this integral has a divergence at order $\epsilon^{-4}$ with a coefficient of weight one (a logarithm) so it has a weight drop.

In sec.~\ref{app:3D-tardigrade} we consider similar calculations in three dimensions, where infrared singularities are more severe.  The structure of the integrals turns out to be very different and it involves square roots already at the integrand level.

\section{Soft permanent pinches}
\label{sec:tadpole-residue}

In this section we present a few examples of infrared singularities arising from soft loop kinematics.

\begin{figure}
\centering
\includegraphics{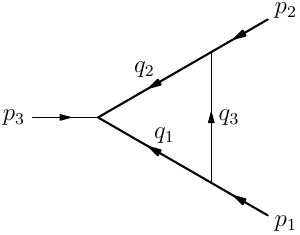}
\caption{Triangle integral with two on-shell massive propagators.  The two external momenta are on-shell $p_1^2 = m_1^2$ and $p_2^2 = m_2^2$ and the internal propagators $q_1$ and $q_2$ have masses $m_1$, $m_2$ respectively.}
\label{fig:triangle}
\end{figure}

The integrand of the triangle in fig.~\ref{fig:triangle} is
\begin{equation}
  \omega = \frac {d^4 q_3}{(q_1^2 - m_1^2) (q_2^2 - m_2^2) q_3^2},
\end{equation}
where $q_1 = p_1 - q_3$ and $q_2 = p_2 + q_3$ with $p_1^2 = m_1^2$ and $p_2^2 = m_2^2$.  There is a Landau triangle singularity where $q_3 = 0$ so the momentum $q_3$ is soft.  Since the Landau singularity is at a singular point of the on-shell space, we do a blow-up\footnote{Such blow-ups were considered recently in ref.~\cite{Vergu:2025mag}.} of the singularity at the tip of the light-cone via a change of coordinates $q_3 = \sigma (1, \vec{y})$.  In these new coordinates we have
\begin{equation}
  \omega = \frac {\sigma^3 d \sigma d^3 \vec{y}}{\sigma^4 (1 - \vec{y}^2) (2 p_1 \cdot (1, \vec{y}) + \sigma (1 - \vec{y}^2)) (-2 p_2 \cdot (1, \vec{y}) + \sigma (1 - \vec{y}^2))}.
\end{equation}
Taking a residue at $\sigma = 0$ we find
\begin{equation}
  \operatorname{res}_{\sigma = 0} \omega = -\frac 1 4 \frac {d^3 \vec{y}}{(1 - \vec{y}^2) (p_1 \cdot (1, \vec{y})) (p_2 \cdot (1, \vec{y}))}.
\end{equation}
Next, we want to take a residue when $\vec{y}^2 = 1$.  For this purpose we use the stereographic parameterization
\begin{equation}
  \vec{y} = \frac {\rho}{1 + z_1^2 + z_2^2} (2 z_1, 2 z_2, 1 - z_1^2 - z_2^2).
\end{equation}
Using the fact that
\begin{equation}
  d^3 \vec{y} = \frac {4 \rho^2 d \rho d z_1 d z_2}{(1 + z_1^2 + z_2^2)^2}
\end{equation}
and $y^2 = \rho^2$ we find
\begin{equation}
  \operatorname{res}_{\rho = 1} \operatorname{res}_{\sigma = 0} \omega =
  \frac 1 2 \frac {d z_1 d z_2}{D_1 D_2},
\end{equation}
where
\begin{equation}
  D_i = p_i \cdot (1 + z_1^2 + z_2^2, 2 z_1, 2 z_2, 1 - z_1^2 - z_2^2),
\end{equation}
for $i = 1, 2$.

We can rewrite
\begin{equation}
  D_1 = (p_1^0 + p_1^3) \Bigl((z_1 - \frac {p_1^1}{p_1^0 + p_1^3})^2 + (z_2 - \frac {p_1^2}{p_1^0 + p_1^3})^2 + \frac {m_1^2}{(p_1^0 + p_1^3)^2}\Bigr),
\end{equation}
and similarly for $D_2$.  We have
\begin{equation}
  \operatorname{res}_{\rho = 1} \operatorname{res}_{\sigma = 0} \omega =
  \frac 1 2 \frac 1 {(p_1^0 + p_1^3) (p_2^0 + p_2^3)} \frac {d^2 z}{((z - \pi_1)^2 + \mu_1^2) ((z - \pi_2)^2 + \mu_2^2)},
\end{equation}
where
\begin{equation}
  \mu_1 = \frac {m_1}{p_1^0 + p_1^3}, \qquad
  \mu_2 = \frac {m_2}{p_2^0 + p_2^3}
\end{equation}
and
\begin{equation}
  z = (z_1, z_2), \qquad
  \pi_1 = \frac 1 {p_1^0 + p_1^3} (p_1^1, p_1^2), \qquad
  \pi_2 = \frac 1 {p_2^0 + p_2^3} (p_2^1, p_2^2).
\end{equation}

We have
\begin{equation}
  \int_{\mathbb{R}^2} \frac {d^2 z}{((z - \pi_1)^2 + \mu_1^2) ((z - \pi_2)^2 + \mu_2^2)} = \frac {\pi}{\sqrt{\lambda}} \log \frac {\sigma_{12} + \mu_1^2 + \mu_2^2 + \sqrt{\lambda}}{\sigma_{12} + \mu_1^2 + \mu_2^2 - \sqrt{\lambda}},
\end{equation}
for $\sigma_{12} = (\pi_1 - \pi_2)^2$ and $\lambda = (\sigma_{12} + (\mu_1 + \mu_2)^2) (\sigma_{12} + (\mu_1 - \mu_2)^2)$.  This is the bubble integral in two-dimensional Euclidean signature.

One can show that
\begin{equation}
  \sigma_{12} = (\pi_1 - \pi_2)^2 = -\mu_1^2 - \mu_2^2 + \frac {s_{12} - m_1^2 - m_2^2}{(p_1^0 + p_1^3) (p_2^0 + p_2^3)}.
\end{equation}
Using these identities we can compute that
\begin{equation}
  (p_1^0 + p_1^3) (p_2^0 + p_2^3) \sqrt{\lambda} = \sqrt{(s_{12} - (m_1 + m_2)^2)(s_{12} - (m_1 - m_2)^2)},
\end{equation}
so in the end the integral over the permanent pinch kinematics is
\begin{multline}
  \int_{S^2} \operatorname{res}_{\rho = 1} \operatorname{res}_{\sigma = 0} \omega =
  \frac 1 2 \frac {\pi}{\sqrt{(s_{12} - (m_1 + m_2)^2)(s_{12} - (m_1 - m_2)^2)}} \\ \log \frac {s_{12} - m_1^2 - m_2^2 + \sqrt{(s_{12} - (m_1 + m_2)^2)(s_{12} - (m_1 - m_2)^2)}}{s_{12} - m_1^2 - m_2^2 - \sqrt{(s_{12} - (m_1 + m_2)^2)(s_{12} - (m_1 - m_2)^2)}}.
\end{multline}
This is the infrared divergence of the triangle integral (see ref.~\cite[eq.~4.14]{Ellis:2007qk}).

If instead we have a box integral with one particle of mass $m_1$ and one particle of mass $m_2$ interacting by an exchange of two massless particles, then the infrared divergence is twice that of the triangle.  The interpretation is that there are two permanent pinches, one for each of the massless particles.  Both massless particles going soft does not produce a permanent pinch, since then the outgoing momenta are forced to be equal to the incoming momenta.

Let us contrast the calculation above with the calculation of the leading singularity.  Consider the triangle residue
\begin{multline}
    \operatorname{res} \frac{d^4 q_3}{(q_1^2 - m_1^2) (q_2^2 - m_2^2) q_3^2} =
    \frac{d q_3^3}{\frac{\partial (q_1^2 - m_1^2, q_2^2 - m_2^2, q_3^2)}{\partial (q_3^0, q_3^1, q_3^2)}} =\\
    \frac{d q_3^3}{8 \det \begin{pmatrix}
        (q_3 - p_1)^0 & (q_3 + p_2)^0 & q_3^0 \\
        (q_3 - p_1)^1 & (q_3 + p_2)^1 & q_3^1 \\
        (q_3 - p_1)^2 & (q_3 + p_2)^2 & q_3^2
    \end{pmatrix}} =\\
    \frac{d q_3^3}{8 (q_3^0 (p_2^1 p_1^2 - p_2^2 p_1^1) - q_3^1 (p_2^0 p_1^2 - p_2^2 p_1^0) + q_3^2 (p_2^0 p_1^1 - p_2^1 p_1^0))}.
\end{multline}

This residue depends on the ordering of the cut propagators (since they appear in the columns of the Jacobian matrix).  Obviously we would like the computed leading infrared singularities to be independent on these orderings.  Presumably one should orient the integration domain (homology cycle) in such a way as to compensate for this ordering of propagators, but so far we have not tried to give a detailed prescription for orientations.

The solution to the constraints
\begin{gather}
    q_3^2 = 0, \qquad
    (q_3 + p_2)^2 - m_2^2 = 0, \qquad
    (q_3 - p_1)^2 - m_1^2 = 0,
\end{gather}
can be obtained in the center of mass frame of the $p_1$ and $p_2$ momenta where we can take
\begin{gather}
    p_1 = (p_1^0, p, 0, 0), \qquad
    p_2 = (p_2^0, -p, 0, 0).
\end{gather}
Solving the on-shell conditions $p_1^2 = m_1^2$, $p_2^2 = m_2^2$ and $s = p_{12}^2 = (p_1^0 + p_2^0)^2$ we find
\begin{gather}
    p_1^0 = \sqrt{p^2 + m_1^2}, \qquad
    p_2^0 = \sqrt{p^2 + m_2^2}, \\
    p^2 = \frac{\lambda(s, m_1^2, m_2^2)}{4 s}.
\end{gather}
In these coordinates, we have
\begin{equation}
    p_2^0 p_1^1 - p_2^1 p_1^0 = p (p_1^0 + p_2^0) = \pm \frac{1}{2} \sqrt{\lambda(s, m_1^2, m_2^2)}.
\end{equation}

Finally, the on-shell condition $q_3^2 = 0$ (together with the on-shell conditions $p_1 \cdot q_3 = 0$ and $p_2 \cdot q_3 = 0$) implies that $(q_3^2)^2 + (q_3^3)^2 = 0$.  This has a singularity at $q_3^2  = q_3^3 = 0$.  We have $q_3^2 d q_3^2 = - q_3^3 d q_3^3$.  Away from the singular point we have $\frac{d q_3^2}{q_3^3} = -\frac{d q_3^3}{q_3^2}$.

In the end, we obtain for the residue
\begin{equation}
    \operatorname{res} \frac{d^4 q_3}{q_3^2 (q_2^2 - m_2^2) (q_1^2 - m_1^2)} =
    \pm \frac{1}{4} \frac{1}{\sqrt{\lambda(s, m_1^2, m_2^2)}} \frac{d q_3^3}{q_3^2}.
\end{equation}
Now we can do a blowup and take a residue as usual.  After this we are left with the prefactor
\begin{equation}
    \frac{1}{\sqrt{s - (m_1 + m_2)^2} \sqrt{s - (m_1 - m_2)^2}}.
\end{equation}

This can also be interpreted as taking cuts of the tadpole residue; since the tadpole residue is itself a transcendental function we can compute its monodromies.  The calculation above says that its monodromies can be computed in a straightforward way followed by taking a blow-up and a residue at the end.  The slogan is that the residues anti-commute, even when desingularizations are required.

If we iterate adding soft propagator rungs, the answer can be obtained by applying the residues above one after another.

\begin{figure}
\centering
\includegraphics{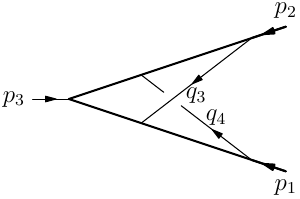}
\caption{A two-loop two-mass three-point integral.}
\label{fig:two-loop-non-planar}
\end{figure}

A more complicated case arises for the diagram in fig.~\ref{fig:two-loop-non-planar}.  In this case we want to analyze the permanent pinch at $q_3 = 0$ and $q_4 = 0$.  However, in this case, if we blow up the singularities at the tips of the light-cones independently, the residues in each of the soft scales vanish.  Each of these blow-ups produces an exceptional divisor which is a two-sphere.  The permanent pinch kinematics we will integrate over contains the product of these two-spheres.

We have the momenta $q_1 = p_1 - q_4$, $q_2 = p_2 - q_3$, $q_1' = p_1 + q_3 - q_4$, $q_2' = p_2 - q_3 + q_4$.  The (inverse) propagators are
\begin{gather}
  D_1 = q_1^2 - m_1^2 = -2 p_1 \cdot q_4 + q_4^2, \\
  D_2 = q_2^2 - m_2^2 = -2 p_2 \cdot q_3 + q_3^2, \\
  D_1' = (q_1')^2 - m_1^2 = -2 p_2 \cdot q_3 + 2 p_2 \cdot q_4 + (q_3 - q_4)^2, \\
  D_2' = (q_2')^2 - m_2^2 = 2 p_1 \cdot q_3 - 2 p_1 \cdot q_4 + (q_3 - q_4)^2.
\end{gather}

If we take
\begin{gather}
  q_3 = \sigma_1 (1, \vec{y}_1), \qquad
  q_4 = \sigma_2 (1, \vec{y}_2),
\end{gather}
then
\begin{gather}
  D_3 = q_3^2 = \sigma_1^2 (1 - \vec{y}_1^2), \\
  D_4 = q_4^2 = \sigma_2^2 (1 - \vec{y}_2^2), \\
  D_1 = \sigma_2 (-2 p_1 \cdot (1, \vec{y}_2) + \sigma_2 (1 - \vec{y}_2^2)), \\
  D_2 = \sigma_1 (-2 p_2 \cdot (1, \vec{y}_1) + \sigma_1 (1 - \vec{y}_1^2)), \\
  D_1' = 2 \sigma_1 p_1 \cdot (1, \vec{y}_1) - 2 \sigma_2 p_1 \cdot (1, \vec{y}_2) + (\sigma_1 - \sigma_2)^2 - (\sigma_1 \vec{y}_1 - \sigma_2 \vec{y}_2)^2, \\
  D_2' = -2 \sigma_1 p_2 \cdot (1, \vec{y}_1) + 2 \sigma_2 p_2 \cdot (1, \vec{y}_2) + (\sigma_1 - \sigma_2)^2 - (\sigma_1 \vec{y}_1 - \sigma_2 \vec{y}_2)^2.
\end{gather}
We also have $d^4 q_3 = \sigma_1^3 d \sigma_1 d^3 \vec{y}_1$, $d^4 q_4 = \sigma_2^3 d \sigma_2 d^3 \vec{y}_2$ whence
\begin{equation}
  \omega = \frac {d \sigma_1 d^3 \vec{y}_1 d \sigma_2 d^3 \vec{y}_2}{(1 - \vec{y}_1^2) (1 - \vec{y}_2^2) (-2 p_1 \cdot (1, \vec{y}_2) + \mathcal{O}(\sigma_2)) (-2 p_2 \cdot (1, \vec{y}_1) + \mathcal{O}(\sigma_1)) D_1' D_2'}.
\end{equation}
Notice that there are no poles in $\sigma_1$ and $\sigma_2$ separately.  Make a change of variable $\sigma_2 = \tau \sigma_1$ and take a residue at $\sigma_1 = 0$ to obtain
\begin{equation}
  \operatorname{res}_{\sigma_1 = 0} \omega = -\frac 1 {2^4} \frac {d^3 \vec{y}_1 d \tau d^3 \vec{y}_2}{(1 - \vec{y}_1^2) (1 - \vec{y}_2^2) d_{1 2} d_{2 1} (d_{1 1} - \tau d_{1 2}) (d_{2 1} - \tau d_{2 2})},
\end{equation}
where $d_{i j} = p_i \cdot (1, \vec{y}_j)$.  Taking two further residues in $\vec{y}_1^2 = 1$ and $\vec{y}_2^2 = 1$ we find
\begin{equation}
  \operatorname{res}_{\vec{y}_1^2 = 1} \operatorname{res}_{\vec{y}_2^2 = 1} \operatorname{res}_{\sigma_1 = 0} \omega = -\frac 1 4 \frac {d^2 \vec{z}_1 d^2 \vec{z}_2 d \tau}{D_{12} D_{21} (D_{1 1} - \tau (1 + \vec{z}_1^2) d_{12}) (d_{21} (1 + \vec{z}_2^2) - \tau D_{22})},
\end{equation}
where $D_{i j} = p_i \cdot (1 + \vec{z}_j^2, 2 \vec{z}_j, 1 - \vec{z}_j^2)$.  Changing coordinates $\tau \to \tau \frac {1 + \vec{z}_2^2}{1 + \vec{z}_1^2}$ we find
\begin{equation}
  \label{eq:double-soft-integrand}
  \operatorname{res}_{\vec{y}_1^2 = 1} \operatorname{res}_{\vec{y}_2^2 = 1} \operatorname{res}_{\sigma_1 = 0} \omega = \frac 1 4 \frac {d^2 \vec{z}_1 d^2 \vec{z}_2 d \tau}{D_{12} D_{21} (D_{1 1} - \tau D_{12}) (D_{21} - \tau D_{22})}.
\end{equation}

We will choose coordinates such that $p_1 = (p_1^0, \vec{0}, p)$, $p_2 = (p_2^0, \vec{0}, -p)$ where, as computed above, $p^2 = \frac {\lambda}{4 s}$ and $p_1^0 = \frac {s + m_1^2 - m_2^2}{2 \sqrt{s}}$ and $p_2^0 = \frac {s - m_1^2 + m_2^2}{2 \sqrt{s}}$.  If we introduce\footnote{In ref.~\cite[eq.~2.5]{Chen:2018dpt} $y$ was defined as $y = \frac {m_2}{m_1}$, but since the quantity we are computing is symmetric under $m_1 \leftrightarrow m_2$, this change of notation is inconsequential.}
\begin{gather}
  x = \frac {\sqrt{s - (m_1 + m_2)^2} - \sqrt{s - (m_1 - m_2)^2}}{\sqrt{s - (m_1 + m_2)^2} + \sqrt{s - (m_1 - m_2)^2}}, \qquad
  y = \frac {m_1}{m_2},
\end{gather}
then we have
\begin{gather}
  \sqrt{\lambda} = m_1 m_2 (x - x^{-1}), \qquad
  p = \frac {m_1 m_2 (x - x^{-1})}{2 \sqrt{s}}, \\
  s - m_1^2 - m_2^2 = - m_1 m_2 (x + x^{-1}), \\
  p_1^0 = \frac {s + m_1^2 - m_2^2}{2 \sqrt{s}} = \frac {m_1 m_2 (2 y - x - x^{-1})}{2 \sqrt{s}}, \\
  p_1^0 + p = \frac {m_1 m_2}{\sqrt{s}} (y - x^{-1}), \qquad
  p_1^0 - p = \frac {m_1 m_2}{\sqrt{s}} (y - x), \\
  p_2^0 + p = \frac {m_1 m_2}{\sqrt{s}} (y^{-1} - x^{-1}), \qquad
  p_2^0 - p = \frac {m_1 m_2}{\sqrt{s}} (y^{-1} - x),
\end{gather}
and therefore
\begin{gather}
  \frac {p_1^0 - p}{p_1^0 + p} = \frac {x (x - y)}{1 - x y}, \qquad
  \frac {p_2^0 - p}{p_2^0 + p} = \frac {x (1 - x y)}{x - y}.
\end{gather}

Then,
\begin{gather}
  D_{1 i} = p_1^0 (1 + \vec{z}_i^2) - p (1 - \vec{z}_i^2) =
  (p_1^0 + p) \Bigl(\vec{z}_i^2 + \frac {p_1^0 - p}{p_1^0 + p}\Bigr) =
  (p_1^0 + p) \Bigl(\vec{z}_i^2 + \frac {x (x - y)}{1 - x y}\Bigr), \\
  D_{2 i} = p_2^0 (1 + \vec{z}_i^2) + p (1 - \vec{z}_i^2) =
  (p_2^0 - p) \Bigl(\vec{z}_i^2 + \frac {p_2^0 + p}{p_2^0 - p}\Bigr) =
  (p_2^0 - p) \Bigl(\vec{z}_i^2 + \frac {x - y}{x (1 - x y)}\Bigr).
\end{gather}

We will integrate this over $\mathbb{R}^2 \times \mathbb{R}^2 \times \mathbb{R}_+$, where we have taken $\tau > 0$ since we take $\sigma_i > 0$.  Since the integrand is a function of $z_i^2$, we can make a change of variables $z_i^2 \to \zeta_i$ and after going to polar coordinates we are left with integrals over $\zeta_i \in [0, \infty)$.  We expect a weight three answer and we have three integrals over $(\zeta_1, \zeta_2, \tau)$.

Defining
\begin{equation}
  \omega_p = \operatorname{res}_{\vec{y}_1^2 = 1} \operatorname{res}_{\vec{y}_2^2 = 1} \operatorname{res}_{\sigma_1 = 0} \omega = \frac 1 4 \frac {d^2 \vec{z}_1 d^2 \vec{z}_2 d \tau}{D_{12} D_{21} (D_{1 1} - \tau D_{12}) (D_{21} - \tau D_{22})},
\end{equation}
and the integration cycle $\gamma_p = \{(\vec{z}_1, \vec{z}_2, \tau) \in \mathbb{R}^2 \times \mathbb{R}^2 \times \mathbb{R}_+\}$, we find the permanent pinch integral
\begin{multline}
  I_p = \int_{\gamma_p} \omega_p =
  \frac {\pi^2}{(p_1^0 + p)^2 (p_2^0 - p)^2} \int_{\mathbb{R}_+} d \zeta_1 \int_{\mathbb{R}_+} d \zeta_2 \int_{\mathbb{R}_+} d \tau \frac 1 {%
    \Bigl(\zeta_2 + \frac {x - y}{x (1 - x y)}\Bigr)
    \Bigl(\zeta_1 + \frac {x (x - y)}{1 - x y}\Bigr)} \\
  \Bigl(\zeta_1 + \frac {x (x - y)}{1 - x y} - \tau \bigl(\zeta_2 + \frac {x (x - y)}{1 - x y}\bigr)\Bigr)^{-1}
  \Bigl(\zeta_1 + \frac {x - y}{x (1 - x y)} - \tau \bigl(\zeta_2 + \frac {x - y}{x (1 - x y)}\bigr)\Bigr)^{-1},
\end{multline}
where we have passed to polar coordinates in the $\vec{z}_1$ and $\vec{z}_2$ planes and we did the angular integrals.  Next, we do a change of variable $\zeta_1 = \frac {x (x - y)}{1 - x y} \hat{\zeta}_1$ and $\zeta_2 = \frac {x - y}{x (1 - x y)} \hat{\zeta}_2$.  These changes of variable map $\mathbb{R}_+$ to itself since in the physical region we have $p_i^0 > \lvert p\rvert$ for a massive particle with mass $m_i$.  After this change of variables we find
\begin{equation}
  I_p = \frac {\pi^2 \frac {1 - x y}{x (x - y)} \frac {x (1 - x y)}{x - y}}{(p_1^0 + p)^2 (p_2^0 - p)^2} \int_{\mathbb{R}_+^3} \frac {d \hat{\zeta}_1 d \hat{\zeta}_2 d \tau}{(\hat{\zeta}_1 + 1) (\hat{\zeta}_2 + 1) (\hat{\zeta}_1 x^{-2} + 1 - \tau (\hat{\zeta}_2 + 1)) (\hat{\zeta}_1 + 1 - \tau (\hat{\zeta}_2 x^2 + 1))}.
\end{equation}

Using the identities above and in particular $s = m_1 m_2 (y + y^{-1} - x - x^{-1})$, we find that the prefactor of the integral simplifies to $\frac {\pi^2}{m_1^2 m_2^2}$.

For positive $\tau$ the integral is divergent if we force the contour to be real.  Instead, we will do a ``Wick rotation'' $\tau \to -\tau$.  The triple integral can be computed to yield:
\begin{multline}
    \int_{\mathbb{R}_+^3} \frac {d \hat{\zeta}_1 d \hat{\zeta}_2 d \tau}{(\hat{\zeta}_1 + 1) (\hat{\zeta}_2 + 1) \bigl(\hat{\zeta}_1 x^{-2} + 1 + \tau (\hat{\zeta}_2 + 1)\bigr) \bigl(\hat{\zeta}_1 + 1 + \tau (\hat{\zeta}_2 x^2 + 1)\bigr)} = \\
    -\frac{4 x^2}{\left(x^2-1\right)^2} \left(
      -\operatorname{Li}_3\left(x^2\right) +
      \operatorname{Li}_2\left(x^2\right) \log (x) +
      \frac 1 3 \log ^3(x) +
      \frac 1 6 \pi ^2 \log (x)+\zeta(3)\right).
\end{multline}

This infrared singularity (for equal masses) has been computed in ref.~\cite[eq.~144, p.~33]{Bonciani:2003te}.  For non-equal masses the same integral was computed in ref.~\cite[eq.~5.4, p.~9]{Chen:2018dpt} with the result\footnote{We have applied a few algebraic transformations and polylogarithm identities to the results obtained in these references.}
\[
  \frac{x^2}{(1-x^2)^2}\Big[\zeta(3)+\zeta(2)\log x+\frac{1}{3}\log^3 x
  +\log x\,\operatorname{Li}_2\!\left(x^2\right)-\operatorname{Li}_3\!\left(x^2\right)\Big].
\]

We now compute the integral above by reducing it to an Aomoto polylogarithm.  If we make a change of variable in
\[
  \int_{\mathbb{R}_+^3} \frac {d x d y d z}{(x + 1) (y + 1) (x/t^2 + 1 + z (y + 1)) (x + 1 + z (y t^2 + 1))},
\]
\begin{gather}
  x \to t (t - t^{-1}) \xi - 1, \qquad
  y \to t^{-1} (t - t^{-1}) \zeta - 1,
\end{gather}
we obtain an integral
\begin{equation}
  \frac 1 {(t - t^{-1})^2} \int \frac {d \xi d \zeta d z}{\xi \zeta (\xi + 1 + z \zeta) (\xi + z \zeta - z)}, \qquad
  \xi > \frac 1 {t^2 - 1}, \quad
  \zeta > \frac {t^2}{t^2 - 1}, \quad
  z > 0.
\end{equation}
If we make a change of variables $w = z \zeta$ we obtain
\begin{equation}
  \frac 1 {(t - t^{-1})^2} \int_\Delta \frac {d \xi d w d z}{\xi w (\xi + w + 1) (\xi + w - z)}, \qquad
  \Delta = \Bigl\lbrace (\xi, w, z) \mid \xi > \frac 1 {t^2 - 1}, w > \frac {t^2}{t^2 - 1} z, z > 0\Bigr\rbrace.
\end{equation}
This can be homogenized to coordinates on $\mathbb{P}^3$ and then it is in Aomoto form (see refs.~\cite{Aomoto:1982, BGSV:1990, Goncharov:1995}):
\begin{equation}
  A(L, M) = \int_{\Delta_L} \omega_M,
\end{equation}
where $L$ and $M$ are simplices in $\mathbb{P}^3$ and $\Delta_L$ is a relative homology cycle in $H_3(\mathbb{P}^3, L)$ and $\omega_M$ is a differential form with poles of order one along the faces of the simplex $M$.
  
Note that for $t > 1$ there are no singularities in the integration domain.  However, the two simplices $L$ and $M$ are not in general position.

An Aomoto polylogarithm in $\mathbb{P}^{n-1}$, where $L$, $M$ are $n-1$-simplices with vertices $V_1, \dots, V_n$ for $L$ and $Z_1, \dots, Z_n$ for $M$ has symbol (see ref.~\cite{Arkani-Hamed:2017ahv} for a derivation):
\begin{multline}
  \label{eq:symbol-aomoto}
  \mathcal{S}(A(L, M)) = \sum_{\rho, \sigma \in S_n} \operatorname{sgn}(\rho) \operatorname{sgn}(\sigma) \langle V_{\rho(2)} Z_{\sigma(2)} \dots Z_{\sigma(n)}\rangle \otimes\\ \langle V_{\rho(2)} V_{\rho(3)} Z_{\sigma(3)} \dots Z_{\sigma(n)}\rangle \otimes \dots \otimes \langle V_{\rho(2)} \dots V_{\rho(n)} Z_{\sigma(n)}\rangle.
\end{multline}

In our case, we have
\begin{gather}
  Z_1 = [-1 \colon 1 \colon 0 \colon 1], \qquad
  Z_2 = [-1 \colon 0 \colon 1 \colon 1], \qquad
  Z_3 = [1 \colon 0 \colon 0 \colon 0], \qquad
  Z_4 = [0 \colon 0 \colon 0 \colon 1], \\
  V_1 = [0 \colon 1 \colon 0 \colon 0], \qquad
  V_2 = [0 \colon 0 \colon t^2 \colon t^2 - 1], \qquad
  V_3 = [0 \colon 0 \colon 1 \colon 0], \qquad
  V_4 = [t^2 - 1 \colon 1 \colon 0 \colon 0].
\end{gather}

Evaluating the symbol using eq.~\eqref{eq:symbol-aomoto} we obtain a number of zero entries.  Expanding, while keeping these factors of zero as formal letters, we can check that they cancel.\footnote{A more careful treatment would proceed by taking a regularization and a limit.  One can check that, if no brackets vanish, then the symbol is independent on projective rescalings.  This is however not true in case some brackets vanish.}  We also drop letters $-1$ (which is equivalent to ignoring two-torsion in the symbol).

These calculations produce a symbol $8 \times t \otimes \bigl(t - t^{-1}\bigr) \otimes t$.  The symbol is obviously integrable since it depends on a single variable.  It is also palindromic.  One can lift the symbol to a function given by an iterated integral
\begin{equation}
  \frac 8 {(x - x^{-1})^2} \int_1^x d \log t \circ d \log \bigl(t - t^{-1}) \circ d \log t,
\end{equation}
where the integral is along a curve in $t$ space going from $1$ to $x$.  We have chosen the base point at $t = 1$ since for $t = 1$ the simplex $\Delta_L$ degenerates (since $V_1 = V_4$ and $V_2 = V_3$).

This function has the following remarkable properties:
\begin{enumerate}
\item it is symmetric under $x \to x^{-1}$, which corresponds to going around the pseudo-threshold singularity.  In other words, the function has no monodromy around the pseudo-threshold.
\item it has a finite limit at $x \to 1$; the terms in the bracket cancel the second order pole in $x$ at $x = 1$.  In other words, not only it does not have a monodromy around the pseudo-threshold, but in fact it does not even have pole singularities there.
\item the prefactor has in the denominator the quantity $m_1 m_2 (x - x^{-1})$ squared.  According to the equations above we have $m_1 m_2 (x - x^{-1}) = \sqrt{\lambda}$ so the prefactor is the square of the one-loop prefactor.
\end{enumerate}

Let us discuss in more detail the geometry of the space on which the differential form in eq.~\eqref{eq:double-soft-integrand} lives.  We have that $\vec{z}_1$ and $\vec{z}_2$ are each real (stereographic) coordinates on a two-sphere.  However, we need to complexify these spheres to be able to avoid the singularities in the denominator.  To complexify we introduce $\psi_i = z_i^1 + i z_i^2$ and $\tilde{\psi}_i = z_i^1 - i z_i^2$.  If $\overline{\psi_i} = \tilde{\psi}_i$ then we recover the initial manifold, before complexification.

Given the complexification above, it maps to a quadric in $\mathbb{P}^3$, via
\begin{equation}
  (\psi, \tilde{\psi}) \mapsto [a \colon b \colon c \colon d] = [1 - \psi \tilde{\psi} \colon (\psi + \tilde{\psi}) \colon -i (\psi - \tilde{\psi}) \colon 1 + \psi \tilde{\psi}].
\end{equation}
The quadric has equation $a^2 + b^2 + c^2 - d^2 = 0$.  Famously, such a quadric is the image of an embedding $\mathbb{P}^1 \times \mathbb{P}^1 \to \mathbb{P}^3$, so the (compact) complexification\footnote{\label{fn:sphere-complex}Sometimes a non-compact complexification is used.  For example, in refs.~\cite{BSMF_1959__87__81_0, phamsingularities} a non-compact complexification of spheres is described (which works uniformly in all dimensions) where the complexification of $S^n$ is identified with the tangent bundle $T S^n$.} of $S^2 \simeq \mathbb{P}^1$ is two copies of $\mathbb{P}^1$.  This can also be obtained in another way.  It is a general fact that from a complex manifold $M$, we can form its complexification as $M \times \bar{M}$, where $\bar{M}$ is $M$ with the opposite complex structure.  Then the original manifold $M$ sits as the diagonal $M \ni p \mapsto (p, \bar{p}) \in M \times \bar{M}$.

The coordinates $\psi$ and $\tilde{\psi}$ transform under independent $\operatorname{PSL}(2)$ transformations (which become related by complex conjugation at the ``real locus'' where $\tilde{\psi} = \overline{\psi}$)
\begin{gather}
  \psi \to \frac {a \psi + b}{c \psi + d}, \qquad
  \tilde{\psi} \to \frac {\tilde{a} \tilde{\psi} + \tilde{b}}{\tilde{c} \tilde{\psi} + \tilde{d}}
\end{gather}
and
\begin{gather}
  d \psi \to \frac {(a d - b c) d \psi}{(c \psi + d)^2}, \qquad
  d \tilde{\psi} \to \frac {(\tilde{a} \tilde{d} - \tilde{b} \tilde{c}) d \tilde{\psi}}{(\tilde{c} \tilde{\psi} + \tilde{d})^2}.
\end{gather}
It follows that:
\begin{gather}
  d \psi_1 \in \Omega^1_{\mathbb{P}^1 \times \mathbb{P}^1 \times \mathbb{P}^1 \times \mathbb{P}^1}(2, 0, 0, 0), \qquad
  d \tilde{\psi}_1 \in \Omega^1_{\mathbb{P}^1 \times \mathbb{P}^1 \times \mathbb{P}^1 \times \mathbb{P}^1}(0, 2, 0, 0), \\
  d \psi_2 \in \Omega^1_{\mathbb{P}^1 \times \mathbb{P}^1 \times \mathbb{P}^1 \times \mathbb{P}^1}(0, 0, 2, 0), \qquad
  d \tilde{\psi}_2 \in \Omega^1_{\mathbb{P}^1 \times \mathbb{P}^1 \times \mathbb{P}^1 \times \mathbb{P}^1}(0, 0, 0, 2), \\
  D_{i 1} \in \mathcal{O}_{\mathbb{P}^1 \times \mathbb{P}^1 \times \mathbb{P}^1 \times \mathbb{P}^1}(1, 1, 0, 0), \qquad
  D_{i 2} \in \mathcal{O}_{\mathbb{P}^1 \times \mathbb{P}^1 \times \mathbb{P}^1 \times \mathbb{P}^1}(0, 0, 1, 1), \\
  \tau \in \mathcal{O}_{\mathbb{P}^1 \times \mathbb{P}^1 \times \mathbb{P}^1 \times \mathbb{P}^1}(1, 1, -1, -1), \\
  D_{i 1} - \tau D_{i 2} \in \mathcal{O}_{\mathbb{P}^1 \times \mathbb{P}^1 \times \mathbb{P}^1 \times \mathbb{P}^1}(1, 1, 0, 0), \\
  D_{1 2} D_{2 1} (D_{1 1} - \tau D_{1 2}) (D_{2 1} - \tau D_{2 2}) \in \mathcal{O}_{\mathbb{P}^1 \times \mathbb{P}^1 \times \mathbb{P}^1 \times \mathbb{P}^1}(3, 3, 1, 1), \\
  d \psi_1 d \tilde{\psi}_1 d \psi_2 d \tilde{\psi}_2 d \tau \in \Omega^5_X(3,3,1,1),
\end{gather}
where $X = \mathbb{P}\Bigl(\mathcal{O}_{\mathbb{P}^1 \times \mathbb{P}^1 \times \mathbb{P}^1 \times \mathbb{P}^1}(1, 1, 0, 0) \oplus \mathcal{O}_{\mathbb{P}^1 \times \mathbb{P}^1 \times \mathbb{P}^1 \times \mathbb{P}^1}(0, 0, 1, 1)\Bigr)$.  This is a fiberwise compactification to $\mathbb{P}^1$ fibers of the total space of the line bundle $\mathcal{O}_{\mathbb{P}^1 \times \mathbb{P}^1 \times \mathbb{P}^1 \times \mathbb{P}^1}(1, 1, -1, -1)$ on which $\tau$ is the fiber coordinate. Then, the differential form in eq.~\eqref{eq:double-soft-integrand} has zero weight in each of the $\mathbb{P}^1$ factors and is defined over $X \setminus \cup_{i = 1}^4 S_i$ where $S_i$ are the hypersurfaces in $X$ defined by $D_{12} = 0$, $D_{21} = 0$, $D_{11} - \tau D_{12} = 0$ and $D_{21} - \tau D_{22} = 0$.  Then,
\begin{equation}
  \frac {d \psi_1 d \tilde{\psi}_1 d \psi_2 d \tilde{\psi}_2 d \tau}{D_{1 2} D_{2 1} (D_{1 1} - \tau D_{1 2}) (D_{2 1} - \tau D_{2 2})} \in \Omega^5_{X \setminus \cup_i S_i}.
\end{equation}

Let us remark that this construction is very special to four dimensions, since this is one of the rare dimensions for which the celestial sphere has a complex structure.  In general, one can consider the equation $\sum_{i = 1}^{n + 1} x_i^2 = 1$ over the complex numbers (which is the construction mentioned in footnote~\ref{fn:sphere-complex}) and homogenize the equation $\sum_{i = 1}^{n + 1} x_i^2 = w^2$ in $\mathbb{P}^{n + 1}$.  This is a compact space.

Let us write the differential form in eq.~\eqref{eq:double-soft-integrand} in global coordinates.  We choose $(\lambda_1, \tilde{\lambda}_1, \lambda_2, \tilde{\lambda}_2)$ homogeneous coordinates on the four $\mathbb{P}^1$.  Then, we choose a two-component homogeneous coordinate $\hat{\tau} = [\hat{\tau}_1 \colon \hat{\tau}_2]$ on the fibers of $\mathbb{P}\Bigl(\mathcal{O}_{\mathbb{P}^1 \times \mathbb{P}^1 \times \mathbb{P}^1 \times \mathbb{P}^1}(1, 1, 0, 0) \oplus \mathcal{O}_{\mathbb{P}^1 \times \mathbb{P}^1 \times \mathbb{P}^1 \times \mathbb{P}^1}(0, 0, 1, 1)\Bigr)$; the coordinate $\tau$ in eq.~\eqref{eq:double-soft-integrand} is $\tau = \frac {\hat{\tau}_1}{\hat{\tau}_2}$.  Then, the differential in eq.~\eqref{eq:double-soft-integrand} can be written as:
\begin{equation}
  \frac {\overbrace{\langle \lambda_1 d \lambda_1\rangle}^{(2000)} \overbrace{[\tilde{\lambda}_1 d \tilde{\lambda}_1]}^{(0200)} \overbrace{\langle \lambda_2 d \lambda_2\rangle}^{(0020)} \overbrace{[\tilde{\lambda}_2 d \tilde{\lambda}_2]}^{(0002)} \overbrace{\langle \hat{\tau} d \hat{\tau}\rangle}^{(1111)}}{\underbrace{(P_1 \cdot \lambda_2 \tilde{\lambda}_2)}_{(0011)} \underbrace{(P_2 \cdot \lambda_1 \tilde{\lambda}_1)}_{(1100)} \underbrace{(\hat{\tau}_2 (P_1 \cdot \lambda_1 \tilde{\lambda}_1) + \hat{\tau}_1 (P_1 \cdot \lambda_2 \tilde{\lambda}_2))}_{(1111)} \underbrace{(\hat{\tau}_2 (P_2 \cdot \lambda_1 \tilde{\lambda}_1) + \hat{\tau}_1 (P_2 \cdot \lambda_2 \tilde{\lambda}_2))}_{(1111)}},
\end{equation}
where we have indicated the weights for each term.  The weights cancel between the numerator and the denominator.

In this language the complexified Lorentz transformations act via $\operatorname{PSL}(2) \times \operatorname{PSL}(2)$ where the left (holomorphic) one acts on $\lambda_i$ and the right (anti-holomorphic) one acts on $\tilde{\lambda}_i$.  There is an induced action on $\hat{\tau}$.

\section{Collinear permanent pinches}
\label{sec:collinear-pinches}

In this section we consider a few example of infrared divergences arising from collinear configurations.

\begin{figure}
\centering
\begin{subfigure}[b]{0.36\linewidth}
    \centering
    \includegraphics{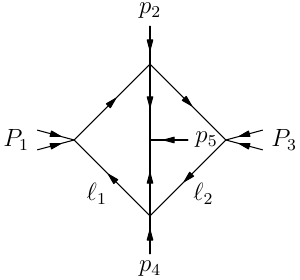}
    \caption{}
    \label{fig:non-planar-parent}
\end{subfigure}\hspace{1em}%
\begin{subfigure}[b]{0.36\linewidth}
    \centering
    \includegraphics{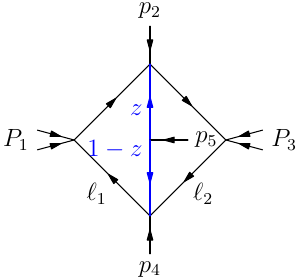}
    \caption{}
    \label{fig:non-planar-p5-pinch}
\end{subfigure}
\caption{(a) Two-loop, five-point (two-mass) non-planar integral,
$I_{\mathrm{5pt, NP}}$, which has elliptic leading divergence.
(b) Its $p_5$-collinear permanent pinch: the upper and lower
blue lines carry $z p_5$ and $(1-z)p_5$, respectively,
with $0<z<1$.}
\label{fig:non-planar}
\end{figure}

Consider the integral in fig.~\ref{fig:non-planar}.\footnote{This example was suggested to us in conversations with Johannes Henn and Jaroslav Trnka.}  We want to compute its leading divergence.  Its bubble permanent pinch with external momentum $p_5$ contributes an integral of a four-mass box, which degenerates to a three-mass box integral at the boundaries of integration.

To our knowledge this integral has not been computed analytically yet.

For the four-mass box integral we have (correcting a minus sign in ref.~\cite[eq.~15]{Hodges:2010kq}):
\begin{equation} \label{eq:BW-function}
    I_\square = \int \frac{d^4 x_0}{x_{01}^2 x_{02}^2 x_{03}^2 x_{04}^2} =
    \frac{2 \pi^2 i}{\sqrt{\Delta}} \Bigl(\operatorname{Li}_2(1 - \kappa) - \operatorname{Li}_2(1 - \tilde{\kappa}) + \frac{1}{2} \log ((1 - \kappa) (1 - \tilde{\kappa})) \log \frac{\kappa}{\tilde{\kappa}}\Bigr),
\end{equation}
where
\begin{gather}
    \kappa \tilde{\kappa} = \frac{x_{13}^2 x_{24}^2}{x_{14}^2 x_{23}^2}, \qquad
    (1 - \kappa) (1 - \tilde{\kappa}) = \frac{x_{12}^2 x_{34}^2}{x_{14}^2 x_{23}^2},
\end{gather}
and
\begin{gather}
  \Delta = \lambda(x_{12}^2 x_{34}^2, x_{13}^2 x_{24}^2, x_{14}^2 x_{23}^2), \qquad
  \sqrt{\Delta} = x_{14}^2 x_{23}^2 (\kappa - \tilde{\kappa}).
\end{gather}

This can be related to the Bloch--Wigner function (see ref.~\cite{Zagier2007dilogarithm}).  One can define
\begin{equation}
    D(z) = \Im \operatorname{Li}_2(z) + \arg(1 - z) \log \lvert z\rvert.
\end{equation}
Equivalently, we have
\begin{equation}
    2 i D(z) = \operatorname{Li}_2(z) - \operatorname{Li}_2(\bar{z}) - \frac{1}{2} \log(z \bar{z}) (\operatorname{Li}_1(z) - \operatorname{Li}_1(\bar{z})).
\end{equation}
We have that
\begin{equation}
    D(z) = -D(1 - z) = -D(z^{-1}).
\end{equation}

The Bloch--Wigner function is a function of one variable but it is natural to introduce a two-variable function
\begin{equation}
    D(z, \tilde{z}) = \operatorname{Li}_2(z) - \operatorname{Li}_2(\tilde{z}) - \frac 1 2 \log(z \tilde{z}) (\operatorname{Li}_1(z) - \operatorname{Li}_1(\tilde{z})).
\end{equation}

One can also introduce a function of four variables (see ref.~\cite{Zagier2007dilogarithm}) by
\begin{equation}
    \tilde{D}(z_0, z_1, z_2, z_3) = D\bigl(\frac{z_{02} z_{13}}{z_{03} z_{12}}\bigr).
\end{equation}
In this language, for a permutation $\sigma \in S_4$ we have
\begin{equation}
    \tilde{D}(z_{\sigma(0)}, z_{\sigma(1)}, z_{\sigma(2)}, z_{\sigma(3)}) = (-1)^{\lvert \sigma\rvert} \tilde{D}(z_0, z_1, z_2, z_3).
\end{equation}

An alternative form was presented\footnote{The value of the four-mass box computed with the formula in ref.~\cite{Bourjaily:2013mma} is half of that one can compute with \texttt{pySecDec}.  We have included an extra factor of $2$ below to get agreement with the \texttt{pySecDec} result.} in ref.~\cite[eq.~2.6] {Bourjaily:2013mma}:
\begin{equation} 
    I_\square = \frac{2 i \pi^2}{x_{13}^2 x_{24}^2 {\delta}} \Bigl(\operatorname{Li}_2(\alpha) + \operatorname{Li}_2(\beta) - \operatorname{Li}_2(1) + \frac 1 2 \log u \log v - \log(\alpha) \log (\beta)\Bigr),
\end{equation}
where
\begin{gather}
    u = \frac{x_{12}^2 x_{34}^2}{x_{13}^2 x_{24}^2}, \qquad
    v = \frac{x_{23}^2 x_{14}^2}{x_{13}^2 x_{24}^2}, \qquad
    \delta = \sqrt{\lambda(u, v, 1)}, \\
    \alpha = \frac{1}{2} (1 - u + v + \delta), \qquad
    \beta = \frac{1}{2} (1 + u - v + \delta).
\end{gather}

We have
\begin{gather} \label{eq:four-mass-x}
    x_{12}^2 = P_1^2, \qquad
    x_{23}^2 = (p_2 + z p_5)^2, \qquad
    x_{34}^2 = P_3^2, \qquad
    x_{14}^2 = (p_4 + (1 - z) p_5)^2, \\
    x_{13}^2 = (P_1 + p_2 + z p_5)^2, \qquad
    x_{24}^2 = (P_1 + p_4 + (1 - z) p_5)^2.
\end{gather}

Now the kinematics of the four-mass box depends on $z$ and we want to perform the integral
\begin{equation}
    \int_0^1 d z I_\square(z).
\end{equation}
This is an integral of elliptic type, similar to the one in ref.~\cite{Caron-Huot:2012awx, Bourjaily:2017bsb}.  In these works elliptic polylogarithms arose as integrals of a product of a holomorphic one-form on an elliptic curve times a polylogarithmic function, which is the form we obtained here as well.  Here one can show that the elliptic function in $z$ is non-singular for $z \neq 0$ and $z \neq 1$.

Since the integrals are elliptic and they have not been analytically computed yet, we do a numerical check.  We choose the following Euclidean kinematic point
\begin{equation}
\begin{gathered}
 P_1^2=-3,\qquad P_3^2=-\frac1{16},\qquad
 p_2^2=p_4^2=p_5^2=0,\\
 (s_{12},s_{13},s_{14},s_{23},s_{24},s_{34})
 =\left(-1,-\frac{33}{16},-1,-1,-\frac1{16},-1\right),
\end{gathered}
\end{equation}
where $s_{ij}=(p_i+p_j)^2$, $p_1\equiv P_1$, $p_3\equiv P_3$,
with this choice,~\eqref{eq:four-mass-x} becomes
\begin{equation}
\begin{gathered}
 x_{12}^2=-3,\qquad x_{23}^2=-z,\qquad
 x_{34}^2=-\frac1{16},\qquad x_{14}^2=-(1-z),\\
 x_{13}^2=x_{24}^2=-1.
\end{gathered}
\end{equation}
Consequently, $u=\frac3{16}$, and $v=z(1-z)$.
Numerically integrating the box gives
\begin{equation}
 I_{\mathrm{5pt, NP}}\big|_{\epsilon^{-1}}=-\int_0^1 dz\,\frac{I_{\square}(z)}{i\pi^2}
 =-7.15253466004994599284469230206\ldots\,.
\end{equation}
An independent evaluation of the original two-loop integral using
\texttt{pySecDec}, with the same propagator definition and the above
kinematics, yields
\begin{equation}
 I^{\texttt{pySecDec}}_{\mathrm{5pt, NP}}\big|_{\epsilon^{-1}}
 =-7.1525346698\pm0.0000000065,
\end{equation}
where the subscript, $-1$, denotes the coefficient of the leading $1/\epsilon$ pole. We remark the same integral in three dimensions ($D=3-2\epsilon$) has a $\epsilon^{-1}$ leading pole coefficient that is given by simply an elementary transcendental function. The derivation is relegated to the appendix~\ref{app:3D-tardigrade}.

\begin{figure}[t]
    \centering
    \begin{subfigure}[t]{0.32\linewidth}
        \centering
        \includegraphics[width=\linewidth]{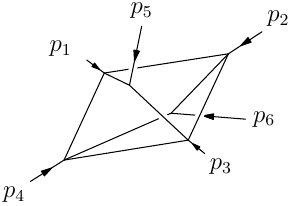}
        \caption{Original three-loop graph.}
        \label{fig:crossed-box-parent}
    \end{subfigure}\hfill
    \begin{subfigure}[t]{0.32\linewidth}
        \centering
        \includegraphics[width=\linewidth]{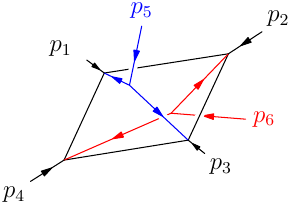}
        \caption{Double-collinear pinch.}
        \label{fig:crossed-box-pinch}
    \end{subfigure}\hfill
    \begin{subfigure}[t]{0.32\linewidth}
        \centering
        \includegraphics[width=\linewidth]{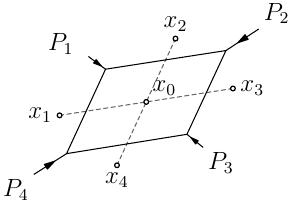}
        \caption{Reduced four-mass box.}
        \label{fig:crossed-box-reduced}
    \end{subfigure}
    \caption{The six-point crossed box (a) and its double-collinear pinch in (b), where blue and red lines are collinear with $p_5$ and $p_6$, respectively. In (c), $x_0$ is the box integration point and the outer
        dual coordinates satisfy $P_i=x_i-x_{i+1}$ with $x_i$ given in eq.~\eqref{eq:pinch-kin}.}
    \label{fig:crossed-box-subfigures}
\end{figure}

Next, we consider a six-point three-loop crossed box (CB) integral (with all massless lines) as shown in Fig.~\ref{fig:crossed-box-parent}, whose leading pole coefficient is given by a $K3$ surface.
On the pinch kinematics shown in Fig.~\ref{fig:crossed-box-pinch}, 
\begin{align} 
    P_1&=p_1+z p_5, & P_2&=p_2+w p_6,\nonumber\\
    P_3&=p_3+(1-z)p_5, & P_4&=p_4+(1-w)p_6.
\end{align}

The leading ${\epsilon^{-2}}$ coefficient is given by the two-fold integral over the four-mass box that already appeared in eq.~\eqref{eq:BW-function}
\begin{equation} \label{eq:Cminus2_6pt}
    I_{\mathrm{CB}}\big|_{\epsilon^{-2}}=\int_0^1 d z\int_0^1 d w\,\frac{I_\square(z,w)}{i\pi^2}\,,
    \qquad I_\square=\int\frac{d^4x_0}{x_{01}^2 x_{02}^2 x_{03}^2 x_{04}^2}\,,
    \end{equation}
and the external kinematics are given by 
\begin{alignat}{2} 
\label{eq:pinch-kin}
    x_{12}^2 &= (p_1+z p_5)^2,
    &\quad x_{23}^2 &= (p_2+w p_6)^2, \nonumber\\
    x_{34}^2 &= (p_3+(1-z)p_5)^2,
    &\quad x_{14}^2 &= (p_4+(1-w)p_6)^2,\\
    x_{13}^2 &= (p_1+p_2+z p_5+w p_6)^2,
    &\quad x_{24}^2 &= (p_2+p_3+w p_6+(1-z)p_5)^2. \nonumber
\end{alignat}

The integral $I_\square$ above has the square root $\Delta = \lambda(x_{12}^2 x_{34}^2, x_{13}^2 x_{24}^2, x_{14}^2 x_{23}^2)$. Plugging in eq.~\eqref{eq:pinch-kin}, the polynomial $\Delta(z,w)$ has bi-degree $(4,4)$ in $z$ and $w$, which gives a $K3$ surface.  This can be homogenized to become a polynomial of bi-degree $(4,4)$ over $\mathbb{P}^1 \times \mathbb{P}^1$.  Then $\sqrt{\Delta}$ has bi-degree $(2,2)$ and one can form a homogeneity zero nowhere vanishing holomorphic\footnote{It is not completely obvious that the form is holomorphic.  To show this, let us denote $y^2 = \Delta(z, w)$.  In an affine patch of $\mathbb{P}^1 \times \mathbb{P}^1$ we have $\omega = \frac {d z d w}{y}$.  This is holomorphic in this patch, except potentially at $y = 0$.  If we differentiate the equation above we find $2 y d y = d z (\partial_z \Delta) + d w (\partial_w \Delta)$.  Then we have
\[
\omega = \frac {d z d w} y = \frac {2 d y d w}{\partial_z \Delta} = -\frac {2 d y d z}{\partial_w \Delta}.
\]
If the equations $\Delta = 0$, $\partial_z \Delta = 0$ and $\partial_w \Delta = 0$ do not have any simultaneous solutions then one can cover the domain with three different coordinate patches where at least one of the writings above is manifestly holomorphic.} two-form given by
\[
\frac {\omega_{\mathbb{P}^1}(z) \omega_{\mathbb{P}^1}(w)}{\sqrt{\Delta}}.
\]
This then implies that the canonical class is trivial and the variety is Calabi-Yau.  In order to show that his is a K3 surface we also need to show that it is simply connected, but that follows from a standard computation of the first homology.

We also remark that this K3 is elliptically fibered in two different ways.  Indeed, fixing $z$ or $w$ we obtain the elliptic case treated above.

We employ numerical integration in the following kinematic point
\begin{alignat}{3}
    p_1 &= (0,3,2,5),   &\quad p_2 &= (0,-7,4,1), &\quad p_3 &= (0,2,-9,4)\,, \nonumber \\
    p_4 &= (0,1,2,-10), &\quad p_5 &= (1,1,0,0),  &\quad p_6 &= (-1,0,1,0)\,.
\end{alignat}
The two-fold pinch residue eq.~\eqref{eq:Cminus2_6pt} gives
\begin{equation}
    I_{\mathrm{CB}}\big|_{\epsilon^{-2}}
    = 4.07009601254\times 10^{-4}.
\end{equation}
As an independent check, we evaluated the original three-loop
integral with all eight propagators in \texttt{pySecDec}, using
the same kinematics.
The coefficient of $\epsilon^{-2}$ is
\begin{equation}
    I^{\texttt{pySecDec}}_{\mathrm{CB}}\big|_{\epsilon^{-2}}
    = 4.07009087375\times 10^{-4} \;\pm\; 9.56\times 10^{-10},
\end{equation}
in agreement with the pinch calculation within the quoted
integration uncertainty.
\section{A dilogarithmic integral}
\label{sec:a-dilog-integral}

\begin{figure}
\centering
\includegraphics{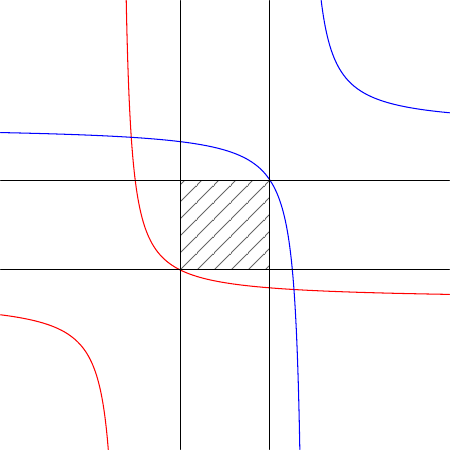}
\caption{Two bilinear curves in $\mathbb{P}^1 \times \mathbb{P}^1$, one in red and one in blue together with the integration domain $[0, 1] \times [0, 1]$.  In principle one has to do blow-ups at the vertices where the integration domain intersects the two curves so that the integral can be interpreted as a pairing between relative homology and cohomology classes.}
\label{fig:p1xp1}
\end{figure}

In this section we study a few dilogarithmic integrals.  A simple dilogarithmic integral is given by Aomoto dilogarithms.  Another version, which appears from double-bubble permanent pinches is given by
\begin{equation}
    \label{eq:p1xp1-integral}
    \int \frac{\omega_{\mathbb{P}^1} \omega_{\mathbb{P}^1}}{Q_{1, 1}^{(1)} Q_{1, 1}^{(2)}},
\end{equation}
where $\omega_{\mathbb{P}^1}$ is the weight two one-form on $\mathbb{P}^1$ and $Q_{1, 1}^{(i)}$ are polynomials of homogeneity weight one in the homogeneous coordinates of each of the two $\mathbb{P}^1$.  Hence the differential two-form is of homogeneity zero.  The integral is over a two-dimensional domain in $\mathbb{P}^1 \times \mathbb{P}^1$ (see fig.~\ref{fig:p1xp1}).

Explicitly, we have to compute an integral of the type
\begin{equation}
    \int_0^1 d x \int_0^1 d y \frac{1}{(a_{10} x + a_{01} y + x y) (b_{10} (1 - x) + b_{01} (1 - y) + (1 - x) (1 - y))}.
\end{equation}
This is not the most general $\mathbb{P}^1 \times \mathbb{P}^1$ integral, but its polar part intersects the integration domain in two points, as can be seen in fig.~\ref{fig:p1xp1}.\footnote{To write the ``motive'' of this integral we need to blow up $\mathbb{P}^1 \times \mathbb{P}^1$ at these two intersection points, whereupon the integration domain becomes a hexagon.  See e.g.\ refs.~\cite{Bloch:2013tra, 2023arXiv230500789D} for details on such constructions.}

Since integrals of this (and related types) are ubiquitous in permanent pinch integrals, a general study of their properties may be worthwhile.  This would complement the study of Aomoto polylogarithms in refs.~\cite{BeiVarGon90, BeiVarGon91}.  These references computed the coproduct, showed they form an algebra (closure under multiplication), computed the antipode and a number of other properties.

We can make a change of coordinates which preserves the integration limits by applying M\"obius transformations in each $\mathbb{P}^1$.  For example, if we take
\begin{gather}
    x \to \frac{x}{\alpha x + (1 - \alpha)}, \qquad
    y \to \frac{y}{\beta y + (1 - \beta)}.
\end{gather}
By taking
\begin{gather}
    \alpha = \frac{-1 + 2 a_{01} - a_{10}}{3 a_{01}}, \qquad
    \beta = \frac{-1 - a_{01} + 2 a_{10}}{3 a_{10}}.
\end{gather}
This yields an integral
\begin{multline}
    3 (2 a_{01} b_{01}-a_{01} b_{10}-a_{10} b_{01}+2 a_{10} b_{10}-a_{01}-a_{10}-b_{01}-b_{10}-1)^{-1}  \\
    \int_0^1 d x \int_0^1 d y \frac{1}{(x + y + x y) (A (1 - x) + B (1 - y) + (1 - x)(1 - y))},
\end{multline}
for
\begin{gather}
    A = \frac{3 a_{1 0} b_{1 0}}{-2 a_{01} b_{01}+a_{01} b_{10}+a_{10} b_{01}-2 a_{10} b_{10}+a_{01}+a_{10}+b_{01}+b_{10}+1}, \\
    B = \frac{3 a_{01} b_{01}}{-2 a_{01} b_{01}+a_{01} b_{10}+a_{10} b_{01}-2 a_{10} b_{10}+a_{01}+a_{10}+b_{01}+b_{10}+1}.
\end{gather}

We therefore want to compute
\begin{equation}
    \label{eq:phi-def}
    \Phi(A, B) = \int_0^1 d x \int_0^1 d y \frac{1}{(x + y + x y) (A (1 - x) + B (1 - y) + (1 - x)(1 - y))}.
\end{equation}
We have $\Phi(B, A) = \Phi(A, B)$.

We can compute the leading singularity in the usual way.  We have
\begin{multline}
    \operatorname{res}_{x + y + x y = 0} \operatorname{res}_{A (1 - x) + B (1 - y) + (1 - x)(1 - y) = 0} \\ \frac{d x d y}{(x + y + x y) (A (1 - x) + B (1 - y) + (1 - x)(1 - y))} = \\ \pm \frac{1}{\sqrt{9 + 12 A + 12 B + 4 A B + 4 A^2 + 4 B^2}}.
\end{multline}
We denote $\Delta = 9 + 12 A + 12 B + 4 A B + 4 A^2 + 4 B^2$.

A symbol-level calculation we omit leads us to define
\begin{gather}
   z \tilde{z} = \frac{A}{3 (1 + A + B)}, \qquad
   (1 - z) (1 - \tilde{z}) = \frac{B}{3 (1 + A + B)},
\end{gather}
with solution
\begin{gather}
    z = \frac{3 + 4 A + 2 B + \sqrt{\Delta}}{6 (1 + A + B)}, \qquad
    \tilde{z} = \frac{3 + 4 A + 2 B - \sqrt{\Delta}}{6 (1 + A + B)}.
\end{gather}
When expressed in terms of $z$ and $\tilde{z}$ we obtain the symbol
\begin{equation}
  \label{eq:D-symbol}
    -\frac{1}{2} (z \tilde{z}) \otimes \frac{1 - z}{1 - \tilde{z}} + \frac{1}{2} ((1 - z)(1 - \tilde{z})) \otimes \frac{z}{\tilde{z}}.
\end{equation}

This is the symbol of
\[
    -D(z, \tilde{z}) = \operatorname{Li}_2(1 - z) - \operatorname{Li}_2(1 - \tilde{z}) + \frac{1}{2} \log((1 - z)(1 - \tilde{z})) \log \frac{z}{\tilde{z}},
\]
So it is reasonable to guess that the answer will be $D(z, \tilde{z})$.

\begin{figure}
\centering
\begin{subfigure}[b]{0.36\linewidth}
    \centering
    \includegraphics{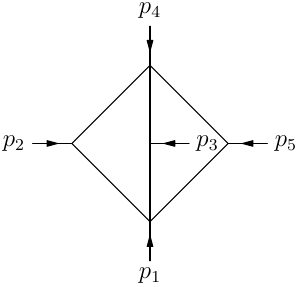}
    \caption{}
    \label{fig:tardigrade-massless-parent}
\end{subfigure}\hspace{1em}%
\begin{subfigure}[b]{0.36\linewidth}
    \centering
    \includegraphics{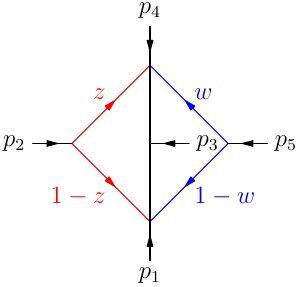}
    \caption{}
    \label{fig:tardigrade-massless-p25-pinch}
\end{subfigure}
\caption{(a) A non-planar two-loop five-point integral studied
in ref.~\cite[fig.~1]{Chicherin:2017dob}. We are using the same
labeling as in that reference.
(b) Its double-collinear pinch involving $p_2$ and $p_5$.
The upper and lower red lines carry $z p_2$ and $(1-z)p_2$;
the upper and lower blue lines carry $w p_5$ and $(1-w)p_5$,
with $0<z,w<1$.}
\label{fig:tardigrade-massless}
\end{figure}

Let us consider the infrared singularities of the integral in fig.~\ref{fig:tardigrade-massless}.  It has been considered in ref.~\cite{Bern_2016} (topology $(i)$ in their table~3) and it has been computed analytically in ref.~\cite{Chicherin:2017dob}.

This integral has three double-bubble pinches.  The integral arising from the double-bubble pinch involving external momenta $2$ and $5$ is
\begin{equation}
    J_{25} = \int_0^1 d z \int_0^1 d w \frac{1}{(z s_{2 4} + w s_{4 5} + z w s_{2 5}) ((1 - z) s_{1 2} + (1 - w) s_{1 5} + (1- z) (1 - w) s_{2 5})},
\end{equation}
where $s_{i j} = (p_i + p_j)^2$.  This can be rewritten as
\begin{equation}
    J_{25} = \frac{1}{s_{25}^2} \int_0^1 d z \int_0^1 d w \frac{1}{(z a_{1 0} + w a_{0 1} + z w) ((1 - z) b_{1 0} + (1 - w) b_{0 1} + (1- z) (1 - w))},
\end{equation}
where
\begin{gather}
    a_{1 0} = \frac{s_{2 4}}{s_{2 5}}, \qquad
    a_{0 1} = \frac{s_{4 5}}{s_{2 5}}, \qquad
    b_{1 0} = \frac{s_{1 2}}{s_{2 5}}, \qquad
    b_{0 1} = \frac{s_{1 5}}{s_{2 5}}.
\end{gather}
This can be rewritten as
\begin{equation}
    J_{2 5} = \frac{1}{s_{25}^2} \frac{3}{1 + a_{0 1} + a_{1 0} + b_{0 1} + b_{1 0} + a_{0 1} b_{1 0} + a_{1 0} b_{0 1} - 2 a_{0 1} b_{0 1} - 2 a_{1 0} b_{1 0}} \Phi(A, B).
\end{equation}
Using the fact that
\begin{gather}
    \kappa_{2 5} \tilde{\kappa}_{2 5} = \frac{A}{3 (1 + A + B)} = \frac{s_{1 2} s_{2 4}}{s_{1 3} s_{3 4}}, \qquad
    (1 - \kappa_{2 5}) (1 - \tilde{\kappa}_{2 5}) = \frac{B}{3 (1 + A + B)} = \frac{s_{1 5} s_{4 5}}{s_{1 3} s_{3 4}}
\end{gather}
and the expression for $\Phi$ we find\footnote{The way we defined the Bloch-Wigner function $D(\kappa, \tilde{\kappa})$ it has leading singularity $\frac{1}{2}$, hence the compensating factor of two below.}
\begin{equation}
    J_{2 5} = -\frac{2}{\sqrt{\delta}} D(\kappa_{2 5}, \tilde{\kappa}_{2 5}),
\end{equation}
where $\delta = \det(s_{i j})_{1 \leq i, j \leq 4}$.\footnote{\label{fn:five-point-rels}All the determinants of Gram matrices (obtained by excluding one of the five momenta) are equal, by momentum conservation.  The kinematics of $J_{2 5}$ can expressed in terms of momenta $p_1, p_2, p_4, p_5$ only, by rewriting $s_{1 3} = s_{2 4} + s_{2 5} + s_{4 5}$, etc.  However, even these two-point Mandelstam invariants excluding $p_3$ are not independent since $(p_1 + p_2 + p_4 + p_5)^2 = p_3^2 = 0$ and therefore $s_{1 2} + s_{1 4} + s_{1 5} + s_{2 4} + s_{2 5} + s_{4 5} = 0$.  These relations are useful when comparing Gram determinants to the discriminant of the quadratic equation for $(\kappa, \tilde{\kappa})$.  A more symmetric choice is to express everything in terms of neighboring two-point Mandelstam invariants $s_{i, i+1}$.}

We find
\begin{gather}
    \kappa_{2 5} = \frac{s_{1 2} s_{2 4} + s_{1 3} s_{3 4} - s_{1 5} s_{4 5} + \sqrt{\delta}}{2 s_{1 3} s_{3 4}}, \qquad
    \tilde{\kappa}_{2 5} = \frac{s_{1 2} s_{2 4} + s_{1 3} s_{3 4} - s_{1 5} s_{4 5} - \sqrt{\delta}}{2 s_{1 3} s_{3 4}},
\end{gather}
and
\begin{equation}
    \delta = \lambda(s_{12} s_{2 4}, s_{1 3} s_{3 4}, s_{1 5} s_{4 5}),
\end{equation}
and $\lambda(x, y, z) = x^2 + y^2 + z^2 - 2 x y - 2 x z - 2 y z$.

The full infrared divergence is a sum of these permanent pinch contributions:
\begin{equation}
    -\frac{2}{\sqrt{\delta}} (D(\kappa_{2 5}, \tilde{\kappa}_{2 5}) + D(\kappa_{3 5}, \tilde{\kappa}_{3 5}) + D(\kappa_{2 3}, \tilde{\kappa}_{2 3})).
\end{equation}

Interestingly, we have
\begin{gather}
    \kappa_{3 5} = \tilde{\kappa}_{2 5}^{-1}, \qquad
    \tilde{\kappa}_{3 5} = \kappa_{2 5}^{-1}, \\
    \kappa_{2 3} = (1 - \tilde{\kappa}_{2 5}^{-1})^{-1}, \qquad
    \tilde{\kappa}_{2 3} = (1 - \kappa_{2 5}^{-1})^{-1}.
\end{gather}
Using the identities satisfied by the Bloch-Wigner dilogarithm we have
\begin{equation}
    D(\kappa_{3 5}, \tilde{\kappa}_{3 5}) =
    D(\tilde{\kappa}_{2 5}^{-1}, \kappa_{2 5}^{-1}) =
    -D(\tilde{\kappa}_{2 5}, \kappa_{2 5}) =
    D(\kappa_{2 5}, \tilde{\kappa}_{2 5}).
\end{equation}
Similarly, we have
\begin{equation}
    D(\kappa_{2 3}, \tilde{\kappa}_{2 3}) =
    D(\kappa_{2 5}, \tilde{\kappa}_{2 5}).
\end{equation}
Hence, the three permanent pinch contributions, despite having very different origins, are \emph{equal}!

In the end, the leading infrared divergence can be written
\begin{equation}
    -\frac{6}{\sqrt{\delta}} D(\kappa_{2 5}, \tilde{\kappa}_{2 5}) =
    -\frac{6}{\sqrt{\delta}} D(\kappa_{3 5}, \tilde{\kappa}_{3 5}) =
    -\frac{6}{\sqrt{\delta}} D(\kappa_{2 3}, \tilde{\kappa}_{2 3}).
\end{equation}

This integral was computed in ref.~\cite{Chicherin:2017dob}.  We only compare with the leading infrared divergence.  Its symbol can be read from~\cite[eq.~4.12]{Chicherin:2017dob} and its full functional form can be read from~\cite[eq.~4.17]{Chicherin:2017dob}, which we reproduce here without the algebraic prefactor (equal to $\frac 6 {\sqrt{\delta}}$ in the notations above):
\begin{equation}
  \label{eq:chicherin_2018}
  \operatorname{Li}_2(W_{26}) + \operatorname{Li}_2(W_{30}) - \operatorname{Li}_2(W_{26} W_{30}) - 1/2 \log W_{26} \log W_{30} - \pi^2/6,
\end{equation}
where
\begin{equation}
  W_{25 + i} = (a_{i, i+1, i+2, i+3} - \sqrt{\Delta_5})/(a_{i, i+1, i+2, i+3} + \sqrt{\Delta_5}),
\end{equation}
for
\begin{gather}
  a_{1,2,3,4} = \operatorname{tr}(p_4 p_5 p_1 p_2), \qquad
  \operatorname{tr}_5 = \operatorname{tr}(\gamma_5 p_4 p_5 p_1 p_2),
\end{gather}
and $\Delta_{5}^2 = \operatorname{tr}_5^2$.  The indices of $a$ are considered modulo five.

Abbreviating $x = W_{26}$ and $y = W_{30}$, its symbol is
\begin{equation}
  -\frac 1 2 \frac {y (1 - x)^2}{(1 - x y)^2} \otimes x - \frac 1 2 \frac {x (1 - y)^2}{(1 - x y)^2} \otimes y.
\end{equation}
Comparing with the symbol of the function $D(z, \tilde{z})$ in eq.~\eqref{eq:D-symbol} and solving $z$ and $\tilde{z}$ from $x = \frac {1 - z}{1 - \tilde{z}}$ and $y = \frac {\tilde{z}}{z}$, we find
\begin{gather}
  z = \frac {1 - x}{1 - x y}, \qquad
  \tilde{z} = \frac {y (1 - x)}{1 - x y}.
\end{gather}

Applying Abel's five-term identity
\begin{equation}
  \operatorname{Li}_2(x) + \operatorname{Li}_2(y) - \operatorname{Li}_2(x y) = \operatorname{Li}_2 \bigl(\frac {x (1 - y)}{1 - x y}\bigr) + \operatorname{Li}_2 \bigl(\frac {y (1 - x)}{1 - x y}\bigr) + \log \frac {1 - x}{1 - x y} \log \frac {1 - y}{1 - x y}
\end{equation}
to eq.~\eqref{eq:chicherin_2018}, we can rewrite it as
\begin{equation}
  \operatorname{Li}_2(1 - z) + \operatorname{Li}_2(\tilde{z}) + \log z \log (1 - \tilde{z}) - \frac 1 2 \log \frac {1 - z}{1 - \tilde{z}} \log \frac {\tilde{z}}{z} - \frac {\pi^2} 6.
\end{equation}
Finally, we can apply
\begin{equation}
  \operatorname{Li}_2(\tilde{z}) - \frac {\pi^2} 6 = -\operatorname{Li}_2(1 - \tilde{z}) - \log \tilde{z} \log (1 - \tilde{z}),
\end{equation}
to obtain $D(z, \tilde{z})$.

Using the fact that $\operatorname{tr}(a b c d) = 4 (a \cdot b) (c \cdot d) - 4 (a \cdot c) (b \cdot d) + 4 (a \cdot d) (b \cdot c)$ and the identities in footnote~\ref{fn:five-point-rels} we can show that $W_{26} = \frac {\tilde{\kappa}_{23}}{\kappa_{23}}$ and $W_{30} = \frac {1 - \kappa_{23}}{1 - \tilde{\kappa}_{23}}$.  This concludes the proof that the result in ref.~\cite{Chicherin:2017dob} is equal to our result above, after applying some dilogarithm identities.

The equality of the three contributions to the infrared singularities can be proved explicitly at the level of the integrals.  Indeed, let us denote $\bar{t} = 1 - t$, $\bar{x} = 1 - x$, etc.\ for brevity.  Then, by Feynman parameterization we have
\begin{multline}
f(a, b, c, d) = \int_0^1 d x \int_0^1 d y \frac 1 {(a x + b y + x y) (c \bar{x} + d \bar{y} + \bar{x} \bar{y})} = \\
\int_0^1 d t \int_0^1 d x \int_0^1 d y \frac 1 {\bigl(\bar{t} (a x + b y + x y) + t (c \bar{x} + d \bar{y} + \bar{x} \bar{y})\bigr)^2}.
\end{multline}
The denominator can be written
\begin{equation}
x (b y + (1 + c + d) t - (1 + b + d) t y) +
\bar{x} ((1 + a + b) \bar{t} + d \bar{y} - (1 + b + d) \bar{t} \bar{y})
\end{equation}
so by Feynman de-parameterization we have
\begin{multline}
f(a, b, c, d) =
\int_0^1 d t \int_0^1 d y \frac 1 {(b y + (1 + c + d) t - (1 + b + d) t y) ((1 + a + b) \bar{t} + d \bar{y} - (1 + b + d) \bar{t} \bar{y})} =\\
\frac 1 {(1 + b + d) ^2} f\bigl(-\frac {1 + c + d}{1 + b + d}, -\frac b {1 + b + d},  -\frac {1 + a + b}{1 + b + d}, -\frac d {1 + b + d}\bigr). 
\end{multline}

For the two-loop integral, we have
\begin{gather}
a = \frac {s_{24}}{s_{25}}, \qquad
b = \frac {s_{45}}{s_{25}}, \qquad
c = \frac {s_{12}}{s_{25}}, \qquad
d = \frac {s_{15}}{s_{25}}.
\end{gather}

Then the arguments in the identity above become:
\begin{gather}
-\frac {1 + c + d}{1 + b + d} = \frac {s_{34}}{s_{35}}, \qquad
-\frac {b}{1 + b + d} = \frac {s_{45}}{s_{35}}, \qquad
-\frac {1 + a + b}{1 + b + d} = \frac {s_{13}}{s_{35}}, \qquad
 -\frac d {1 + b + d} = \frac {s_{15}}{s_{35}},
\end{gather}
where we have used $s_{12} + s_{15} + s_{25} = s_{34}$, $s_{15} + s_{25} + s_{45} = -s_{35}$, etc.

This proves the invariance of the infrared integral under the $p_2 \leftrightarrow p_3$ transformation.  The other symmetries work the same.

\section{More Explicit Calculations}
\label{sec:explicit-calculations}

We will use the spinor language to take residues.  We have
\begin{equation}
  \operatorname{res}_{q^2 = 0} \frac {d^4 q}{q^2} =
  \frac i 4 \operatorname{res} \frac {d q^{1 \dot{1}} \wedge d q^{1 \dot{2}} \wedge d q^{2 \dot{1}} \wedge d q^{2 \dot{2}}}{q^{1 \dot{1}} q^{2 \dot{2}} - q^{1 \dot{2}} q^{2 \dot{1}}} =
  \left.\frac i 4 \frac {d q^{1 \dot{2}} \wedge d q^{2 \dot{1}} \wedge d q^{2 \dot{2}}}{q^{2 \dot{2}}}\right\rvert_{q^2 = 0}.
\end{equation}
Given that when $q^2 = 0$ we can write $q^{\alpha \dot{\alpha}} = \lambda^\alpha \tilde{\lambda}^{\dot{\alpha}}$, we have
\begin{equation}
  \operatorname{res}_{q^2 = 0} \frac {d^4 q}{q^2} =
  \frac i 4 \Bigl(-\langle \lambda d \lambda\rangle d^2 \tilde{\lambda} + d^2 \lambda [\tilde{\lambda} d \tilde{\lambda}]\Bigr).
\end{equation}

We will use the following property:
\begin{equation}
  \operatorname{res}_{\langle \lambda a\rangle = 0} \frac {d^2 \lambda}{\langle \lambda a\rangle} =
  \left.\frac {d \lambda^1 \wedge d \lambda^2}{\langle d \lambda a\rangle}\right\rvert_{\langle \lambda a\rangle = 0} =
  \frac {\langle \ast d \lambda\rangle}{\langle \ast a\rangle}.
\end{equation}
The ratio $\frac {\langle \ast \lambda\rangle}{\langle \ast a\rangle}$ is independent on the choice of reference spinor $\ast$ since $\langle \lambda a\rangle = 0$ implies that $\lambda \propto a$.

We also have
\begin{equation}
  \operatorname{res}_{\langle \lambda a\rangle = 0} \frac {\langle \lambda d \lambda\rangle}{\langle \lambda a\rangle} =
    \frac {\langle \lambda d \lambda\rangle}{\langle d \lambda a\rangle} = -\frac {\langle \ast \lambda\rangle}{\langle \ast a\rangle}.
\end{equation}

If we want to take two residues, there are two options for the third denominator $(p - q)^2 = 0$: $\langle \lambda \lambda_p\rangle = 0$ or $[\tilde{\lambda} \tilde{\lambda}_p] = 0$.  In practice, we need to take residues in \emph{both}, to localize on the permanent pinch kinematics.  Choosing to take the residue in $\langle \lambda \lambda_p\rangle = 0$ first, we have
\begin{equation}
  \label{eq:bubble-residue-partial}
  \operatorname{res}_{\substack{q^2 = 0\\ \langle \lambda \lambda_p\rangle = 0}} \frac {d^4 q}{q^2 (q - p)^2} =
  \frac i 4 \frac {-\langle \lambda d \lambda\rangle d^2 \tilde{\lambda} + d^2 \lambda [\tilde{\lambda} d \tilde{\lambda}]}{-\langle d \lambda \lambda_p\rangle [\tilde{\lambda} \tilde{\lambda}_p]} =
  -\frac i 4 \Bigl(\frac {\langle \ast \lambda\rangle}{\langle \ast \lambda_p\rangle} \frac {d^2 \tilde{\lambda}}{[\tilde{\lambda} \tilde{\lambda}_p]} + \frac {\langle \ast d \lambda\rangle}{\langle \ast \lambda_p\rangle} \frac {[\tilde{\lambda} d \tilde{\lambda}]}{[\tilde{\lambda} \tilde{\lambda}_p]}\Bigr),
\end{equation}
where the answer is evaluated at $\langle \lambda \lambda_p\rangle = 0$ and $q = \lambda \tilde{\lambda}$.  This intermediate result will be useful in the following.  Now consider taking another residue to localize the integral to the permanent pinch kinematics
\begin{equation}
  \operatorname{res}_{\substack{q^2 = 0, \\ \langle \lambda \lambda_p\rangle = 0, \\ [\tilde{\lambda} \tilde{\lambda}_p] = 0}} \frac {d^4 q}{q^2 (q - p)^2}
  = -\frac i 4 \Bigl(
  \frac {\langle \ast \lambda\rangle}{\langle \ast \lambda_p\rangle} \frac {[\tilde{\ast} d \tilde{\lambda}]}{[\tilde{\ast} \tilde{\lambda}_p]} +
  \frac {\langle \ast d \lambda\rangle}{\langle \ast \lambda_p\rangle} \frac {[\tilde{\ast} \tilde{\lambda}]}{[\tilde{\ast} \tilde{\lambda}_p]}
  \Bigr).
\end{equation}
We remark that this residue is imaginary, which can be explained as follows.  When applying a complex conjugation, the holomorphic and anti-holomorphic spinors get exchanged but this also exchanges the order in which the residues in $\langle \lambda \lambda_p\rangle = 0$ and $[\tilde{\lambda} \tilde{\lambda}_p] = 0$ are taken.  Since residues anti-commute, this means that under complex conjugation the residue picks up a sign so it is purely imaginary.

At the pinch kinematics we have $\langle \lambda \lambda_p\rangle = 0$ so $\lambda = \zeta \lambda_p$ and $[\tilde{\lambda} \tilde{\lambda}_p] = 0$ so $\tilde{\lambda} = \tilde{\zeta} \tilde{\lambda}_p$ for some $\zeta, \tilde{\zeta} \in \mathbb{C}$.  Then we have that the residue is, up to a numerical factor,\footnote{We are assuming here that $p$ is a parameter such as an external momentum which is constant under differentiation.  If instead $p$ is also an internal momentum, as will sometimes be the case below, then we have $\frac {[\tilde{\ast} d \tilde{\lambda}]}{[\tilde{\ast} \tilde{\lambda}_p]} = d \frac {[\tilde{\ast} \tilde{\lambda}]}{[\tilde{\ast} \tilde{\lambda}_p]} + \frac {[\tilde{\ast} \tilde{\lambda}] [\tilde{\ast} d \tilde{\lambda}_p]}{[\tilde{\ast} \tilde{\lambda}_p]^2}$.  If $p$ is involved in a pinch kinematics we have that $p \parallel p_e$ for $p_e$ some external momentum, so $\lambda_p = \zeta_p \lambda_e$ and $\tilde{\lambda}_p = \tilde{\zeta}_p \tilde{\lambda}_e$ with $p = \zeta_p \tilde{\zeta}_p p_e$.  In that case, we have $\frac {[\tilde{\ast} d \tilde{\lambda}]}{[\tilde{\ast} \tilde{\lambda}_p]} = d \tilde{\zeta} + \tilde{\zeta} \frac {d \tilde{\zeta}_p}{\tilde{\zeta}_p} = \frac {d (\tilde{\zeta} \tilde{\zeta}_p)}{\tilde{\zeta}_p}$, where we have used $\frac {[\tilde{\ast} \tilde{\lambda}]}{[\tilde{\ast} \tilde{\lambda}_p]} = \tilde{\zeta}$ and $[\tilde{\ast} d \tilde{\lambda}_p] = [\tilde{\ast} \tilde{\lambda}_e] d \tilde{\zeta}_p$.  Adding the holomorphic contribution, we obtain $\zeta \frac {d (\tilde{\zeta} \tilde{\zeta}_p)}{\tilde{\zeta}_p} + \frac {d (\zeta \zeta_p)}{\zeta_p} \tilde{\zeta} = \frac {d (\zeta \tilde{\zeta} \zeta_p \tilde{\zeta}_p)}{\zeta_p \tilde{\zeta}_p} = \frac {d (z z_p)}{z_p}$.  If this is wedged into a term containing $d z_p$, then only the $d z$ part survives and the result looks the same as for the constant $p$ case.} $d (\zeta \tilde{\zeta}) = d z$, where $q = z p$ and $z$ is the momentum fraction.  The complementary momentum fraction is given by $-d z  = d (1 - z)$.

Note that we are treating the two momenta $q$ and $p - q$ in very different ways.  The residue in $q^2 = 0$ drops the form degree by one while the residues in $(p - q)^2 = 0$ drop the form degree by two.  This happens despite the fact
that the differential form has a symmetry under the exchange of $q$ and $p - q$.

\begin{figure}
  \centering
  \includegraphics{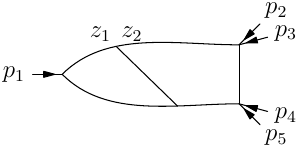}
  \caption{A two-loop box-triangle ($\mathrm{BT}$) integral, denoted as $I_{\mathrm{BT},2}$.}
  \label{fig:two-loop-A}
\end{figure}

We now want to compute the residue corresponding to the permanent pinch which arises for the integral in fig.~\ref{fig:two-loop-A}.  The first attempt to compute the residue corresponding to the maximal permanent pinch in fig.~\ref{fig:two-loop-A} is to use result described in sec.~\ref{sec:general-properties} and compute the residue as a ratio involving the determinant of the Jacobian, as follows
\begin{multline}
  \operatorname{res}_{q_1^2 = q_2^2 = (q_1 - q_2)^2 = (p_1 - q_1)^2 = (p_1 - q_2)^2 = 0} \frac {d^4 q_1 d^4 q_2}{q_1^2 q_2^2 (p_1 - q_1)^2 (q_1 - q_2)^2 (p_1 - q_2)^2} = \\
  \frac {d q_1^{2 \dot{2}} d q_2^{2 \dot{1}} d q_2^{2 \dot{2}}}{\det \frac {\partial (q_1^2, q_2^2, (p_1 - q_1)^2, (q_1 - q_2)^2, (p_1 - q_2)^2)}{\partial (q_1^{1 \dot{1}}, q_1^{1 \dot{2}}, q_1^{2 \dot{1}}, q_2^{1 \dot{1}}, q_2^{1 \dot{2}})}},
\end{multline}
but this does not work since the determinant of the Jacobian matrix vanishes at the permanent pinch locus where $q_1 = z_1 p_1$ and $q_2 = z_2 q_1 = z_1 z_2 p_1$.  This does \emph{not} mean that the residue is ill-defined, just that it is trickier to compute.

We can apply the results above to take some of the residues\footnote{Below we do not keep careful track the signs arising from swapping differential forms and residue operations.  This is legitimate since in the end we will show that these residues vanish.}
\begin{multline}
  \operatorname{res}_{\substack{q_1^2 = 0 \\ \langle\lambda_1 \lambda_{p_1}\rangle = 0}}
  \frac {d^4 q_1}{q_1^2 (q_1 - p_1)^2}
  \operatorname{res}_{\substack{q_2^2 = 0 \\ [\tilde{\lambda}_2 \tilde{\lambda}_1] = 0}}
  \frac {d^4 q_2}{q_2^2 (q_1 - q_2)^2}
  \frac 1 {(p_1 - q_2)^2} = \\
  \frac 1 {16} \frac {(\zeta_1 d^2 \tilde{\lambda}_1 + d \zeta_1 [\tilde{\lambda}_1 d \tilde{\lambda}_1]) (\tilde{\zeta}_2 d^2 \lambda_2 + d (\tilde{\zeta}_1 \tilde{\zeta}_2)/\tilde{\zeta}_1 \langle \lambda_2 d \lambda_2\rangle)}{\zeta_1 \tilde{\zeta}_2 [\tilde{\lambda}_1 \tilde{\lambda}_{p_1}]^2 \langle \lambda_2 \lambda_{p_1}\rangle^2},
\end{multline}
where we have used the notation $\lambda_1 = \zeta_1 \lambda_{p_1}$ and $\tilde{\lambda}_2 = \tilde{\zeta}_2 \tilde{\lambda}_1$.

Next, in order to localize the differential form on the permanent pinch locus we want to take two more residues, one in $\langle \lambda_{p_1} \lambda_2\rangle = 0$ and another in $[\tilde{\lambda}_{p_1} \tilde{\lambda}_1] = 0$.  So now we are in a case where we have \emph{double poles} in two variables, which makes the procedure of taking the last two residues a bit more complicated.

Since this is a second order pole, we include the last propagator in order to obtain a non-vanishing residue.  We compute
\begin{multline}
  \frac 1 {16} \operatorname{res}_{\substack{\langle \lambda_{p_1} \lambda_2\rangle = 0 \\ [\tilde{\lambda}_{p_1} \tilde{\lambda}_2] = 0}}  \frac {(\zeta_1 d^2 \tilde{\lambda}_1 + d \zeta_1 [\tilde{\lambda}_1 d \tilde{\lambda}_1]) (\tilde{\zeta}_2 d^2 \lambda_2 + d (\tilde{\zeta}_1 \tilde{\zeta}_2)/\tilde{\zeta}_1 \langle \lambda_2 d \lambda_2\rangle)}{\zeta_1 \tilde{\zeta}_2 [\tilde{\lambda}_1 \tilde{\lambda}_{p_1}]^2 \langle \lambda_2 \lambda_{p_1}\rangle^2} \times \\ \frac 1 {(s_{23} + \langle \lambda_{p_2} \lambda_2\rangle [\tilde{\lambda}_{p_2} \tilde{\lambda}_2] + \langle \lambda_{p_3} \lambda_2\rangle [\tilde{\lambda}_{p_3} \tilde{\lambda}_2])},
\end{multline}

Eventually, we aim to express the answer in terms of differential forms in $z_1$, $z_2$ which are momentum fractions in the permanent pinch kinematics $q_1 = z_1 p_1$, $q_2 = z_2 q_1 = z_1 z_2 p_1$.  In the permanent pinch kinematics, after taking the residues in $\langle \lambda_{p_1} \lambda_2\rangle = 0$ and $[\tilde{\lambda}_{p_1} \tilde{\lambda}_2] = 0$, we have $\lambda_2 = \zeta_2 \lambda_1 = \zeta_1 \zeta_2 \lambda_{p_1}$ and $\tilde{\lambda}_2 = \tilde{\zeta}_2 \tilde{\lambda}_1 = \tilde{\zeta}_1 \tilde{\zeta}_2 \tilde{\lambda}_{p_1}$.

Next we use
\begin{gather}
  d^2 \lambda = \frac {\langle d \lambda a\rangle \langle d \lambda b\rangle}{\langle a b\rangle}, \qquad
  \langle \lambda c\rangle = \frac {\langle \lambda b\rangle \langle a c\rangle - \langle \lambda a\rangle \langle b c\rangle}{\langle a b\rangle}, \qquad
  \langle d \lambda \lambda\rangle = \frac {\langle d \lambda b\rangle \langle a \lambda\rangle - \langle d \lambda a\rangle \langle b \lambda\rangle}{\langle a b\rangle},
\end{gather}
where we will take $a = \lambda_{p_1}$ and $b = \ast$ and similarly for the anti-holomorphic variables.  If we introduce
\begin{gather}
  \mathsf{x} = \langle \lambda_2 \lambda_{p_1}\rangle, \qquad
  \mathsf{y} = \langle \lambda_2 \ast\rangle, \qquad
  \tilde{\mathsf{x}} = [\tilde{\lambda}_1 \tilde{\lambda}_{p_1}], \qquad
  \tilde{\mathsf{y}} = [\tilde{\lambda}_1 \tilde{\ast}],
\end{gather}
then we have
\begin{gather}
  d^2 \lambda_2 = \frac {d \mathsf{x} d \mathsf{y}}{\langle \lambda_{p_1} \ast\rangle}, \qquad
  \langle \lambda_2 d \lambda_2\rangle = \frac {\mathsf{x} d \mathsf{y} - d \mathsf{x} \mathsf{y}}{\langle \lambda_{p_1} \ast\rangle}, \qquad
  \langle \lambda_{p_i} \lambda_2\rangle = \frac {-\mathsf{y} \langle \lambda_{p_1} \lambda_{p_i}\rangle + \mathsf{x} \langle \ast \lambda_{p_i}\rangle}{\langle \lambda_{p_1} \ast\rangle}, \\
  d^2 \tilde{\lambda}_1 = \frac {d \tilde{\mathsf{x}} d \tilde{\mathsf{y}}}{[\tilde{\lambda}_{p_1} \tilde{\ast}]}, \qquad
  [\tilde{\lambda}_1 d \tilde{\lambda}_1] = \frac {\tilde{\mathsf{x}} d \tilde{\mathsf{y}} - d \tilde{\mathsf{x}} \tilde{\mathsf{y}}}{[\tilde{\lambda}_{p_1} \tilde{\ast}]}, \qquad
    [\tilde{\lambda}_{p_i} \tilde{\lambda}_2] = \tilde{\zeta}_2 \frac {-\tilde{\mathsf{y}} [\tilde{\lambda}_{p_1} \tilde{\lambda}_{p_i}] + \tilde{\mathsf{x}} [\tilde{\ast} \tilde{\lambda}_{p_i}]}{[\tilde{\lambda}_{p_1} \tilde{\ast}]}.
\end{gather}

Applying it to our example, we have
\begin{multline}
  \frac 1 {16} \operatorname{res}_{\substack{\mathsf{x} = 0 \\ \tilde{\mathsf{x}} = 0}}
  \frac {(\zeta_1 d \tilde{\mathsf{x}} d \tilde{\mathsf{y}} + d \zeta_1 (\tilde{\mathsf{x}} d \tilde{\mathsf{y}} - d \tilde{\mathsf{x}} \tilde{\mathsf{y}})) ((\tilde{\zeta}_1 \tilde{\zeta}_2) d \mathsf{x} d \mathsf{y} + d (\tilde{\zeta}_1 \tilde{\zeta}_2) (\mathsf{x} d \mathsf{y} - d \mathsf{x} \mathsf{y}))}{\zeta_1 \tilde{\zeta}_1 \tilde{\zeta}_2 \mathsf{x}^2 \tilde{\mathsf{x}}^2} \\
  \Bigl(s_{23} \langle \lambda_{p_1} \ast\rangle [\tilde{\lambda}_{p_1} \tilde{\ast}] + \tilde{\zeta}_2 \sum_{i = 2, 3}
  (-\mathsf{y} \langle \lambda_{p_1} \lambda_{p_i}\rangle + \mathsf{x} \langle \ast \lambda_{p_i}\rangle)
  (-\tilde{\mathsf{y}} [\tilde{\lambda}_{p_1} \tilde{\lambda}_{p_i}] + \tilde{\mathsf{x}} [\tilde{\ast} \tilde{\lambda}_{p_i}])
\Bigr)^{-1}.
\end{multline}

Now we can take the residues in $\mathsf{x}$ and $\tilde{\mathsf{x}}$ as usual.  The formula above has the structure
\begin{equation}
  \frac 1 {16} \frac {d \mathsf{x} d \tilde{\mathsf{x}}}{\zeta_1 \tilde{\zeta}_1 \tilde{\zeta}_2 \mathsf{x}^2 \tilde{\mathsf{x}}^2} \frac {(\zeta_1 d \tilde{\mathsf{y}} + d \zeta_1 \tilde{\mathsf{y}})
  (\tilde{\zeta}_1 \tilde{\zeta}_2 d \mathsf{y} + d (\tilde{\zeta}_1 \tilde{\zeta}_2) \mathsf{y})}{A + B \mathsf{x} + \tilde{B} \tilde{\mathsf{x}} + C \mathsf{x} \tilde{\mathsf{x}}},
\end{equation}
for
\begin{gather}
  A = s_{23} \langle \lambda_{p_1} \ast\rangle [\tilde{\lambda}_{p_1} \tilde{\ast}] + \tilde{\zeta}_2 \mathsf{y} \tilde{\mathsf{y}} \sum_{i = 2, 3} \langle \lambda_{p_1} \lambda_{p_i}\rangle [\tilde{\lambda}_{p_1} \tilde{\lambda}_{p_i}], \\
  B = -\tilde{\zeta}_2 \tilde{\mathsf{y}} \sum_{i = 2, 3} \langle \ast \lambda_{p_i}\rangle [\tilde{\lambda}_{p_1} \tilde{\lambda}_{p_i}], \qquad
  \tilde{B} = -\tilde{\zeta}_2 \mathsf{y} \sum_{i = 2, 3} \langle \lambda_{p_1} \lambda_{p_i}\rangle [\tilde{\ast} \tilde{\lambda}_{p_i}], \qquad
  C = \tilde{\zeta}_2 \sum_{i = 2, 3} \langle \ast \lambda_{p_i}\rangle [\tilde{\ast} \tilde{\lambda}_{p_i}].
\end{gather}
and its residue is
\begin{equation}
  \frac 1 {16 z_1 \tilde{\zeta}_2} \frac {(2 B \tilde{B} - A C) (\zeta_1 d \tilde{\mathsf{y}} + d \zeta_1 \tilde{\mathsf{y}}) (\tilde{\zeta}_1 \tilde{\zeta}_2 d \mathsf{y} + d (\tilde{\zeta}_1 \tilde{\zeta}_2) \mathsf{y})}{A^3}.
\end{equation}

In the pinch kinematics we have
\begin{gather}
  \mathsf{y} = \zeta_1 \zeta_2 \langle \lambda_{p_1} \ast\rangle, \qquad
  \tilde{\mathsf{y}} = \tilde{\zeta}_1 [\tilde{\lambda}_{p_1} \tilde{\ast}], \\
  A = \langle \lambda_{p_1} \ast\rangle [\tilde{\lambda}_{p_1} \tilde{\ast}] \Bigl(s_{23} + z_1 z_2 \sum_{i = 2, 3} \langle \lambda_{p_1} \lambda_{p_i}\rangle [\tilde{\lambda}_{p_1} \tilde{\lambda}_{p_i}]\Bigr), \\
  B = -\tilde{\zeta}_1 \tilde{\zeta}_2 [\tilde{\lambda}_{p_1} \tilde{\ast}] \sum_{i = 2, 3} \langle \ast \lambda_{p_i}\rangle [\tilde{\lambda}_{p_1} \tilde{\lambda}_{p_i}], \qquad
  \tilde{B} = - \zeta_1 \zeta_2 \tilde{\zeta}_2 \langle \lambda_{p_1} \ast\rangle \sum_{i = 2, 3} \langle \lambda_{p_1} \lambda_{p_i}\rangle [\tilde{\ast} \tilde{\lambda}_{p_i}], \\
  C = \tilde{\zeta}_2 \sum_{i = 2, 3} \langle \ast \lambda_{p_i}\rangle [\tilde{\ast} \tilde{\lambda}_{p_i}].
\end{gather}

The remaining terms in the numerator contribute
\begin{equation}
  (\zeta_1 d \tilde{\mathsf{y}} + d \zeta_1 \tilde{\mathsf{y}})
  (\tilde{\zeta}_1 \tilde{\zeta}_2 d \mathsf{y} + d (\tilde{\zeta}_1 \tilde{\zeta}_2) \mathsf{y}) = \langle \lambda_{p_1} \ast\rangle [\tilde{\lambda}_{p_1} \tilde{\ast}] z_1 d z_1 d z_2.
\end{equation}

We have
\begin{multline}
  2 B \tilde{B} - A C =
  \langle \lambda_{p_1} \ast\rangle [\tilde{\lambda}_{p_1} \tilde{\ast}] \tilde{\zeta}_2 \Bigl(
  2 z_1 z_2 \sum_{i, j = 2, 3} \langle \ast \lambda_{p_i}\rangle [\tilde{\lambda}_{p_1} \tilde{\lambda}_{p_i}] \langle \lambda_{p_1} \lambda_{p_j}\rangle [\tilde{\ast} \tilde{\lambda}_{p_j}] \\
  - (s_{23} + z_1 z_2 \sum_{i = 2, 3} \langle \lambda_{p_1} \lambda_{p_i}\rangle [\tilde{\lambda}_{p_1} \tilde{\lambda}_{p_i}]) \sum_{j = 2, 3} \langle \ast \lambda_{p_j}\rangle [\tilde{\ast} \tilde{\lambda}_{p_j}]
  \Bigr)
\end{multline}

Then the residue becomes
\begin{multline}
  \frac 1 {16} \frac {d z_1 d z_2}{\langle \lambda_{p_1} \ast\rangle [\tilde{\lambda}_{p_1} \tilde{\ast}] \Bigl(s_{23} + z_1 z_2 \sum_{i = 2, 3} \langle \lambda_{p_1} \lambda_{p_i}\rangle [\tilde{\lambda}_{p_1} \tilde{\lambda}_{p_i}]\Bigr)^3} \Bigl(2 z_1 z_2 \sum_{i, j = 2, 3} \langle \ast \lambda_{p_i}\rangle [\tilde{\lambda}_{p_1} \tilde{\lambda}_{p_i}] \langle \lambda_{p_1} \lambda_{p_j}\rangle [\tilde{\ast} \tilde{\lambda}_{p_j}] \\
  - (s_{23} + z_1 z_2 \sum_{i = 2, 3} \langle \lambda_{p_1} \lambda_{p_i}\rangle [\tilde{\lambda}_{p_1} \tilde{\lambda}_{p_i}]) \sum_{j = 2, 3} \langle \ast \lambda_{p_j}\rangle [\tilde{\ast} \tilde{\lambda}_{p_j}]
  \Bigr).
\end{multline}

Using the identity
\begin{equation}
  \langle \alpha P \tilde{\alpha}] \langle \beta P \tilde{\beta}] -
  \langle \beta P \tilde{\alpha}] \langle \alpha P \tilde{\beta}] =
  P^2 \langle \alpha \beta\rangle [\tilde{\alpha} \tilde{\beta}],
\end{equation}
we have that for
\begin{gather}
  \sum_{i, j = 2, 3} \langle \ast \lambda_{p_i}\rangle [\tilde{\lambda}_{p_1} \tilde{\lambda}_{p_i}] \langle \lambda_{p_1} \lambda_{p_j}\rangle [\tilde{\ast} \tilde{\lambda}_{p_j}] = \langle \ast P_{23} \tilde{\lambda}_{p_1}] \langle \lambda_{p_1} P_{23} \tilde{\ast}], \\
  \sum_{i, j = 2, 3} \langle \lambda_{p_1} \lambda_{p_i}\rangle [\tilde{\lambda}_{p_1} \tilde{\lambda}_{p_i}] \langle \ast \lambda_{p_j}\rangle [\tilde{\ast} \tilde{\lambda}_{p_j}] = \langle \lambda_{p_1} P_{23} \tilde{\lambda}_{p_1}] \langle \ast P_{23} \tilde{\ast}]
\end{gather}
in the case $\alpha = \ast$, $\beta = \lambda_{p_1}$, $\tilde{\alpha} = \tilde{\lambda}_{p_1}$, $\tilde{\beta} = \tilde{\ast}$ and $P = P_{23}$
\begin{equation}
  \sum_{i, j = 2, 3} \langle \ast \lambda_{p_i}\rangle [\tilde{\lambda}_{p_1} \tilde{\lambda}_{p_i}] \langle \lambda_{p_1} \lambda_{p_j}\rangle [\tilde{\ast} \tilde{\lambda}_{p_j}] =
  \sum_{i, j = 2, 3} \langle \lambda_{p_1} \lambda_{p_i}\rangle [\tilde{\lambda}_{p_1} \tilde{\lambda}_{p_i}] \langle \ast \lambda_{p_j}\rangle [\tilde{\ast} \tilde{\lambda}_{p_j}] -
  s_{23} \langle \ast \lambda_{p_1}\rangle [\tilde{\ast} \tilde{\lambda}_{p_1}]
\end{equation}

The residue computed above vanishes in cohomology.  Indeed, we have
\begin{gather}
  \frac {d z_1 d z_2}{(A + B z_1 z_2)^2} = d \Bigl(
  \frac {z_1 d z_2}{A (A + B z_1 z_2)}
  \Bigr), \\
  \frac {d z_1 d z_2}{(A + B z_1 z_2)^3} = d \Bigl(
  \frac {z_1 d z_2}{2 A^2 (A + B z_1 z_2)} +
  \frac {z_1 d z_2}{2 A (A + B z_1 z_2)^2}
  \Bigr)
\end{gather}

\begin{figure}
    \centering
    \includegraphics{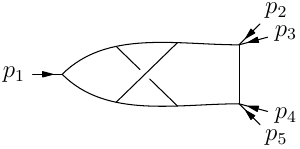}
    \caption{Integral which has a three-loop non-planar permanent pinch, called $I_{\mathrm{rocket},3}$.}
    \label{fig:three-loop-np}
\end{figure}

So the residue of the leading permanent pinch configuration for the box-triangle integral in fig.~\ref{fig:two-loop-A} vanishes.  We next consider a subleading permanent pinch residue, where only the momentum $p_1$ splits into momenta $z p_1$ and $(1 - z) p_1$.  In that case, we are instructed to integrate the box with momenta $z p_1$, $(1 - z) p_1$, $P_2=p_{23}$ and $P_3=p_{45}$ over $z \in [0, 1]$.  It can be shown that the box integral is
\begin{equation}
  I_4=\frac2 {(P_2^2 - P_3^2)^2} \Bigl[
  \frac{\log(-P_3^2)}{z} -
  \frac{\log(-z P_2^2 - (1 - z) P_3^2)}{z (1 - z)} +
  \frac{\log(-P_2^2)}{1-z}\Bigr].
\end{equation}
Next,
\begin{equation}
\int_0^1 I_4 dz = -\frac{\log^2 \big(P_2^2/P_3^2\big)}{(P_2^2 - P_3^2)^2}.
\end{equation}

The leading divergence of the integral in fig.~\ref{fig:two-loop-A} reads\footnote{We note that the rational coefficient is not predicted correctly.  We believe that these numerical coefficients are dependent on the dimension, the graph of the original integral and the permanent pinch Landau graph.  We plan to provide a detailed computation of these factors in future work.}
\begin{equation}
 I_{\mathrm{BT},2}
 =\frac{3}{4}
   \frac{\log^2(s_{45}/s_{23})}{(s_{23}-s_{45})^2}
   \frac{1}{\epsilon}+\mathcal O(\epsilon^0).
 \label{eq:bt2scalar}
\end{equation}
At $s_{23}=-1$, $s_{45}=-2$, its symbolic pole coefficient is $0.360339760438651$, while \texttt{pySecDec} gives $0.36033974455\pm 1.54\times10^{-8}$.

We next compute the contribution to the integral in fig.~\ref{fig:three-loop-np} from a smaller permanent pinch.  The permanent pinch we are considering has the following kinematics: the external momentum $p_1$ splits into $z p_1$ and $(1 - z) p_1$.  Then $(1 - z) p_1$ further splits into $(1 - z) w p_1$ and $(1 - z) (1 - w) p_1$.\footnote{There is a second permanent pinch in which $z p_1$ splits.  By symmetry it contributes the same up to a permutation $p_{23} \leftrightarrow p_{45}$.}  Since in this case the residues are easy to compute, we find that we need to compute the integral over $z, w$ of a pentagon integral with some very special kinematics.  Its momenta read, in clockwise order, $(1 - z)(1 - w) p_1$, $z p_1$, $(1 - z) w p_1$, $p_{23}$ and $p_{45}$.

The analytic result for a pentagon integral with kinematics $z_1 p_1$, $z_2 p_1$, $z_3 p_1$, $P_2$, $P_3$ 
\begin{equation}
  I_5(z_1, z_2, z_3) = \frac 1 {(P_2^2 - P_3^2)^3} \Bigl(
    -\frac {\log (-P_3^2)}{z_1 \bar{z}_3}
    + \frac {\log (-z_1 P_2^2 - \bar{z}_1 P_3^2)}{z_1 \bar{z}_1 z_2}
    - \frac {\log (-\bar{z}_3 P_2^2 - z_3 P_3^2)}{z_2 z_3 \bar{z}_3}
    + \frac {\log (-P_2^2)}{\bar{z}_1 z_3}
  \Bigr),
\end{equation}
where $z_1 + z_2 + z_3 = 1$ and $\bar{z}_i = 1 - z_i$.  This is not convergent in strictly $D = 4$ but it does have a finite limit when $D \to 4$, which is the expression we have used above.

We next want to compute $\int_{\Delta} I_5(z_1, z_2, z_3)$, where $\Delta$ is defined by $z_1 + z_2 + z_3 = 1$ and $z_i > 0$.  Using \texttt{HyperInt} (see ref.~\cite{Panzer:2014caa}) we have computed
\begin{equation}
  \int_0^1 d z \int_0^1 d w I_5((1 - z)(1 - w), z, (1 - z) w) =
  \frac 1 3 \frac {\log^3 (P_2^2/P_3^2)}{(P_2^2 - P_3^2)^3},
\end{equation}
which is a remarkably simple answer.

For the integral in fig.~\ref{fig:three-loop-np} $I_{\mathrm{rocket},3}$, \texttt{SubTropica}~\cite{Giroux:2026tgd} gives
\begin{equation}
 I_{\mathrm{rocket},3}=
 \frac{2}{9}
 \frac{\log^3(s_{45}/s_{23})}{(s_{23}-s_{45})^3}
 \frac{1}{\epsilon^2}+\mathcal O(\epsilon^{-1}).
 \label{eq:rocket3}
\end{equation}
This is invariant under $s_{23}\leftrightarrow s_{45}$.  At
$s_{23}=-1$, $s_{45}=-2$, the analytic coefficient is
\begin{equation}
 I^{\mathrm{SubTropica}}_{\mathrm{rocket},3}=\frac{0.0740054782197621}{\epsilon^2}+\mathcal{O}(\epsilon^{-1})\,.
\end{equation}
The \texttt{pySecDec}~\cite{Heinrich:2023til, Borowka:2017idc} result was
\begin{equation}
 I_{\mathrm{rocket},3}^{\mathrm{pySecDec}}
 =
 \frac{0.0740054769928436
 \pm 1.5214\times 10^{-9}}{\epsilon^2}
 +\mathcal{O}(\epsilon^{-1}),
\end{equation}
so the leading coefficient agrees with eq.~\eqref{eq:rocket3}.

\begin{figure}
  \centering
  \includegraphics{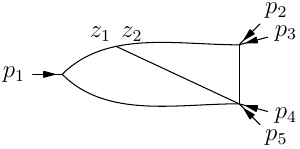}
  \caption{A two-loop permanent pinch, called $I_{\mathrm{BT},2}^{\text{contracted}}$, which is a subtopology of box-triangle with a propagator contracted.}
  \label{fig:two-triangles-ppinch}
\end{figure}

As another example, the leading infrared divergence of the integral in fig.~\ref{fig:two-triangles-ppinch} is given by
\begin{equation}
  \frac 1 {\epsilon^2} \frac {\operatorname{Li}_2(1 - \frac {s_{45}}{s_{23}})}{2 (s_{23} - s_{45})}.
\end{equation}

This can be reproduced from
\begin{equation}
  \int_0^1 d z_1 \int_0^1 d z_2 \frac 1 {(z_1 z_2 p_1 + p_{23})^2} =
  \int_{[0, 1]^2} \frac {d z_1 d z_2}{s_{23} + z_1 z_2 (s_{45} - s_{23})},
\end{equation}
and we conclude by an application of a useful identity
\begin{equation}
  \label{eq:dilog-identity}
  \operatorname{Li}_n(z) = \int_0^1 d x_1 \cdots \int_0^1 d x_n \frac 1 {z^{-1} - x_1 \cdots x_n}.
\end{equation}

\begin{figure}
  \centering
  \includegraphics{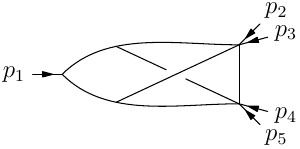}
  \caption{A non-planar three-loop permanent pinch, called $I_{\mathrm{rocket},3}^{\text{contracted}}$.}
  \label{fig:three-loop-ppinch}
\end{figure}

Next we compare with an independent calculation of the leading infrared divergence of the integral in fig.~\ref{fig:two-triangles-ppinch}.

The symbolic \texttt{SubTropica} result at leading order is
\begin{equation}
 I_{\mathrm{BT},2}^{\text{contracted}}
 =\frac{\operatorname{Li}_2(1-s_{45}/s_{23})}
 {2(-s_{23}+s_{45})}\frac{1}{\epsilon^2}
 +\mathcal O(\epsilon^{-1}).
 \label{eq:bt-contracted}
\end{equation}
    At $(s_{23}, s_{45})=(1,2)$, the coefficient is $\pi^2/24=0.411233516712057$.  Its equal-mass limit is
\begin{equation}
 I_{\mathrm{BT},2}^{\mathrm{contracted}}
 \xrightarrow{s_{45}\to s_{23}}
 -\frac{1}{2s_{23}\epsilon^2}
 +\mathcal{O}(\epsilon^{-1}).
\end{equation}

As another example, the leading infrared divergence of the integral in fig.~\ref{fig:three-loop-ppinch} can be computed as the integrals
\begin{equation}
  \int_{[0, 1]^3} \frac {d z_1 d z_2 d z_3}{((z_1 z_2 + (1 - z_1) (1 - z_3)) p_1 + p_{23})^2} =
  \int_{[0, 1]^3} \frac {d z_1 d z_2 d z_3}{s_{23} + (z_1 z_2 + (1 - z_1) (1 - z_3)) (s_{45} - s_{23})}.
\end{equation}

The calculation of the leading infrared divergence of the integral in fig.~\ref{fig:three-loop-ppinch} can be confirmed by an independent calculation.
Its leading pole is
\begin{equation}
 I_{\mathrm{rocket},3}^{\text{contracted}}=-\frac{2}{3\epsilon^3(s_{23}-s_{45})^2}
 \left[
 s_{45}\operatorname{Li}_2\!\left(1-\frac{s_{23}}{s_{45}}\right)
 +s_{23}\operatorname{Li}_2\!\left(1-\frac{s_{45}}{s_{23}}\right)
 \right]+\mathcal O(\epsilon^{-2}).
 \label{eq:rocket-d3-d5-contracted}
\end{equation}
The result is manifestly invariant under
$s_{23}\leftrightarrow s_{45}$.  At $s_{23}=-1$, $s_{45}=-2$, its
coefficient is
\begin{equation}
 \frac{\pi^2}{18}-\frac{2}{3}\log^2 2=0.2280093463372745,
\end{equation}
An independent \texttt{pySecDec} evaluation gives
\begin{equation}
\frac{0.22800934632794 \pm 5.05\times10^{-12}}{\epsilon^3}
+\mathcal{O}(\epsilon^{-2}),
\end{equation}
in agreement with the above analytic coefficient within numerical
integration errors.

\begin{figure}
  \centering
  \includegraphics{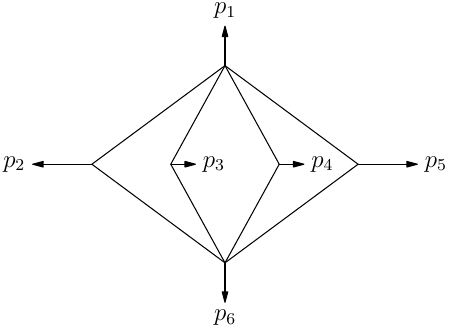}
  \caption{A three-loop six-point integral.}
  \label{fig:3l-6pt}
\end{figure}

Finally, for the integral in fig.~\ref{fig:3l-6pt} in one of the triple bubble permanent pinches, we obtain the integral:
\begin{multline}
  \label{eq:6pt-3l}
  \int_0^1 d x \int_0^1 d y \int_0^1 d z \frac 1 {( x s_{12} + y s_{13} + z s_{14} + x y s_{23} + x z s_{24} + y z s_{34})} \\ \frac 1 {((1 - x) s_{26} + (1 - y) s_{36} + (1 - z) s_{46} + (1 - x)(1- y) s_{23} + (1 - x)(1 - z) s_{24} + (1 - y)(1 - z) s_{34})}.
\end{multline}
This integral is not elliptic by the following argument.  After homogenization, the denominators of the integrand are quadratic forms in $\mathbb{P}^3$.  Two quadrics in $\mathbb{P}^3$ intersect in an elliptic curve, but the integral is elliptic only if the elliptic curve is non-singular (see ref.~\cite{Vergu:2020uur} for a similar geometry arising in a different context).  Denote the two quadrics\footnote{By an abuse of notation we denote the quadric and the $4 \times 4$ matrix associated to its quadratic form equation by the same letter.} by $Q_1$, $Q_2$ and their intersection by $E = Q_1 \cap Q_2$.  The curve $E$ belongs to a pencil $\lambda_1 Q_1 + \lambda_2 Q_2$ of quadrics parameterized by $[\lambda_1 \colon \lambda_2] \in \mathbb{P}^1$.  If the singular members of this pencil (which are the roots in $\lambda$ of $\det (\lambda_1 Q_1 + \lambda_2 Q_2) = 0$) are four different points, then $E$ is smooth (and its $j$-invariant can be computed from the cross-ratio of these points).  However, here we find $\det (\lambda_1 Q_1 + \lambda_2 Q_2) = (\lambda_1 + \lambda_2)^2 \times \text{quadratic}$.  This means that $E$ is singular and there is no obstruction to integrating the integral in eq.~\eqref{eq:6pt-3l} in terms of polylogarithms.

\section{The new pentagon letters at three loops}
\label{sec:new-pentagon-letters}

As we have seen in the previous sections that the leading pole coefficient can contain information such as functions with more involved symbol alphabet in sec.~\ref{sec:a-dilog-integral} (the pentagon letters) and even
elliptic functions in sec.~\ref{sec:collinear-pinches}.
It turns out the we can use the fact to search for new letters occur in the
leading-pole's symbol.
We demonstrate this with two non-planar three-loop five-point
examples, denoted the triple-split kite and the nested-split box, which have letters
beyond the known two-loop~\cite{Chicherin:2020oor} and planar
three-loop~\cite{Liu:2024ont,Chicherin:2025mvc}\footnote{The first
example of a new planar three-loop five-point square root
was identified in the eight-propagator integral of
ref.~\cite[fig.~7(b)]{Chicherin:2024hes}.} pentagon alphabets and their
permutations.
These examples probe function spaces relevant to
full-color N$^3$LO QCD corrections
and are subtopologies of the three-loop five-point
$\mathcal N=4$ SYM
\footnote{See also the recent studies of the cluster algebra structure of the pentagon letters in the $\mathcal N=4$ SYM and QCD amplitudes
\cite{Chicherin:2020umh,Bossinger:2022eiy,Pokraka:2025ali,
Bossinger:2025rhf,Aliaj:2026iny}}
and $\mathcal N=8$ SUGRA amplitude families
of ref.~\cite{Cai:2026cay}.
Some existing programs based on Landau analysis did not
find these letters in direct searches.
\subsection{The triple-split kite: a new square root at three loops}
\label{sec:c8330}

We show that the leading $\epsilon^{-3}$ pole of a five-point three-loop massless Feynman integral can be obtained from triple-split collinear pinch, which is given by a weight-three Goncharov polylogarithm (GPL).
Its symbol contains \emph{new} pentagon letters beyond the known two-loop alphabet~\cite{Gehrmann:2018yef,Chicherin:2020oor} or the recently
determined planar three-loop alphabet~\cite{Liu:2024ont,Chicherin:2025mvc},
even after allowing all $S_5$ permutations of the external legs.

\begin{figure}[htbp]
  \centering
  \includegraphics[width=.8\linewidth]{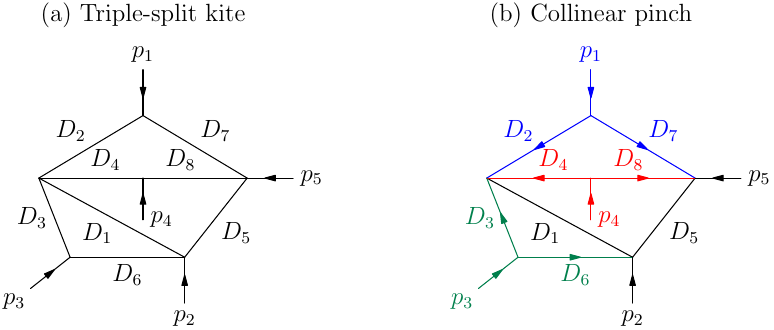}
  \caption{The triple-split kite and its triple $p_1$-, $p_3$- and
  $p_4$-collinear pinch, where the colored propagator pairs
  $(D_2,D_7)$, $(D_3,D_6)$, and $(D_4,D_8)$ carry the
  split momenta, respectively.}
  \label{fig:c8330-pinch}
\end{figure}

The \emph{triple-split kite} (TSK), shown in
Fig.~\ref{fig:c8330-pinch}, is a scalar three-loop five-point \emph{non-planar} integral:
\begin{equation}
 I^{\mathrm{TSK}}(\epsilon)=
 \int\prod_{j=1}^3\frac{d^D\ell_j}{i\pi^{D/2}}\,
 \frac{1}{D_1\cdots D_8}
 =\frac{C_{-3}^{\mathrm{TSK}}}{\epsilon^3}+O(\epsilon^{-2}),
 \quad D=4-2\epsilon .
 \label{eq:c8330-parent}
\end{equation}
We take all $p_i$ incoming and massless, with $\sum_i p_i=0$ and
$s_{ij}=(p_i+p_j)^2$.

Let $z_1,z_3,z_4$ be the fractions of $p_1,p_3,p_4$
carried by the propagators $D_2,D_3,D_4$, respectively, in 
Fig.~\ref{fig:c8330-pinch}. The three collinear momentum-fraction integrations give
the triple pole, leaving the following integral
\begin{equation}
 C_{-3}^{\mathrm{TSK}}
 =-\int_0^1 d z_1\int_0^1 d z_3\int_0^1 d z_4\,
 \frac{1}
 {\bigl(z_1p_1+z_3p_3+z_4p_4\bigr)^2
  \bigl((1-z_1)p_1+(1-z_4)p_4+p_5\bigr)^2}.
 \label{eq:c8330-residue}
\end{equation}
We first integrate over $z_3$
and then $z_1$, which leaves a dilogarithmic numerator over the quadratic denominator
\begin{equation}
 q(z_4)=s_{34}s_{45}z_4(1-z_4)
 -\bigl[s_{15}z_4+s_{23}(1-z_4)\bigr](s_{13}+s_{34}z_4).
 \label{eq:c8330-pinch-quadratic}
\end{equation}
The final $z_4$ integration produces the square root
$\sqrt{\Delta_{\mathrm{TSK}}}$, where
\begin{equation}
 \Delta_{\mathrm{TSK}}
 = \operatorname{disc}_{z_4} q
 = \bigl[s_{34}(s_{45}-s_{23})+s_{13}(s_{23}-s_{15})\bigr]^2
   +4s_{13}s_{14}s_{23}s_{34}\,,
 \label{eq:tsk-root}
\end{equation}
where $\operatorname{disc}_z$ denotes the \emph{discriminant} with respect to
$z$, i.e. $\operatorname{disc}_z(Az^2+Bz+C)=B^2-4AC$.
The degree-four polynomial in $s_{ij}$,  $\Delta_{\mathrm{TSK}}$, is irreducible (not factorized). It is distinct from the five-point
Gram determinant and from the square roots of the planar three-loop
five-point alphabet~\cite{Chicherin:2025mvc} (see eq.(15) therein), even after
all $S_5$ permutations of the external legs.

The direct \texttt{SOFIA} search~\cite{Correia:2025wtb} and \texttt{PLD.jl} \cite{Fevola:2023kaw,Fevola:2023fzn} on the eight-propagator graph, i.e. fig.~\ref{fig:c8330-pinch} (a), did not find the new letter (while the program \texttt{BaikovLetter} \cite{Jiang:2024eaj} finds the letter). The method of
ref.~\cite{Chestnov:2026mpo} found $\Delta_{\mathrm{TSK}}$,
whose Euler characteristic dropped from $52$ to $51$
on $\Delta_{\mathrm{TSK}}$ (\texttt{PLD.jl} \cite{Fevola:2023kaw,Fevola:2023fzn} independently confirmed the Euler-characteristic drop with $\Delta_{\mathrm{TSK}}$ supplied).

The normalized coefficient $\sqrt{\Delta_{\mathrm{TSK}}}\,C_{-3}^{\mathrm{TSK}}$
\footnote{The scalar TSK integrand has the leading singularity 
proportional to $1/\sqrt{\Delta_{\mathrm{TSK}}}$, i.e. has a $dlog$ form with such normalization, which was verified with
\texttt{DlogBasis}~\cite{Henn:2020lye}.} is a weight-three
combination of Goncharov polylogarithms whose symbol contains the three
letters $W_{\mathrm{odd,TSK}}^{(i)}$, $i=1,2,3$. We denote the usual five-point Gram square root by $\sqrt{\Delta_5}$ (where $\Delta_5=\det(2p_i\cdot p_j)_{i,j=1}^4$).
The three odd letters
\footnote{The three odd letters can also be constructed using {\texttt{Effortless}}~\cite[sec.~3.4]{Matijasic:2024too}  with $\sqrt{\Delta_{\mathrm{TSK}}}$ supplied.
In fact, \texttt{Effortless} returned a fourth independent candidate,
\[
W_{\mathrm{odd,TSK}}^{(4)}
=\frac{s_{34}(s_{45}-s_{23})+s_{13}(s_{23}-s_{15})
        -\sqrt{\Delta_{\mathrm{TSK}}}}
       {s_{34}(s_{45}-s_{23})+s_{13}(s_{23}-s_{15})
        +\sqrt{\Delta_{\mathrm{TSK}}}},
\]
which does not appear in the leading-pole symbol.
}
are
\begin{align}
 W_{\mathrm{odd,TSK}}^{(1)}
 &=\frac{s_{13}(s_{23}-s_{15})+s_{34}(s_{23}-s_{45})
         -\sqrt{\Delta_{\mathrm{TSK}}}}
        {s_{13}(s_{23}-s_{15})+s_{34}(s_{23}-s_{45})
         +\sqrt{\Delta_{\mathrm{TSK}}}},\\[4pt]
 W_{\mathrm{odd,TSK}}^{(2)}
 &=\frac{s_{34}(s_{45}-s_{23})-s_{13}(s_{15}+s_{23})
         -\sqrt{\Delta_{\mathrm{TSK}}}}
        {s_{34}(s_{45}-s_{23})-s_{13}(s_{15}+s_{23})
         +\sqrt{\Delta_{\mathrm{TSK}}}},\\[4pt]
 W_{\mathrm{odd,TSK}}^{(3)}
 &=\frac{\Delta_{\mathrm{TSK}}+
         s_{23}s_{14}\bigl[s_{13}(s_{23}-s_{15})+s_{34}(s_{23}-s_{45})\bigr]
         -\sqrt{\Delta_5}\sqrt{\Delta_{\mathrm{TSK}}}}
        {\Delta_{\mathrm{TSK}}+
         s_{23}s_{14}\bigl[s_{13}(s_{23}-s_{15})+s_{34}(s_{23}-s_{45})\bigr]
         +\sqrt{\Delta_5}\sqrt{\Delta_{\mathrm{TSK}}}} .
\end{align}
All three letters invert under a sign flip of $\sqrt{\Delta_{\mathrm{TSK}}}$;
only $W_{\mathrm{odd,TSK}}^{(3)}$ also inverts under a sign flip of
$\sqrt{\Delta_5}$. 
The symbol \cite{Goncharov:2010jf} result of $\sqrt{\Delta_{\mathrm{TSK}}}\,C_{-3}^{\mathrm{TSK}}$
is given by
\begin{equation}
\label{eq:tsk-symbol}
\begin{aligned}
&\left[
  \tfrac12\frac{W_5W_{16}}{W_2W_{20}}
  \odot\frac{W_2W_{19}^2}{W_3W_4W_{20}}
  -\frac{W_{19}}{W_{20}}\otimes\frac{W_{21}}{W_{20}}
  \right]\otimes W_{\mathrm{odd,TSK}}^{(1)} \\[5pt]
&+\left[
  \frac{W_5W_{16}}{W_3W_4}\odot\frac{W_{19}}{W_{20}}
  \right]\otimes W_{\mathrm{odd,TSK}}^{(2)}+\quad+\tfrac12\left[
  \frac{W_3W_4}{W_5W_{16}}\otimes W_{29}
  +\frac{W_3W_4}{W_2W_{20}}\otimes W_{30}
  \right]\otimes W_{\mathrm{odd,TSK}}^{(3)} \,,
\end{aligned}
\end{equation}
where $W_1,\ldots,W_{31}$ denotes the standard two-loop pentagon letters \cite{Gehrmann:2018yef,Chicherin:2020oor}, and we write $x\odot y=x\otimes y+y\otimes x$.

We also checked the full GPL expression (provided in the ancillary file, \texttt{TSK-GPL.m}) against \texttt{pySecDec}~\cite{Borowka:2017idc} on the original
eight-propagator graph. For example, at
$(s_{12},s_{23},s_{34},s_{45},s_{15})=(-3,3,1,1,1)$, the GPL expression
gives $C_{-3}^{\mathrm{TSK}}=-2.4284386553$, in agreement with the
\texttt{pySecDec} value $-2.4284386047\pm5.27\times10^{-8}$.
As a check, we also constructed the canonical $\epsilon$-factorized differential
equations~\cite{Henn:2013pwa} on the
eight-propagator maximal cut (which has six master integrals)
\footnote{We thank Yongqun Xu for independently verifying the new pentagon square root, $\sqrt{\Delta_{\mathrm{TSK}}}$, through the canonical differential
equations method.}
. The differential
equation matrix contains the new letters,
$\mathrm{d}\log W_{\mathrm{odd,TSK}}^{(1)}$ and
$\mathrm{d}\log W_{\mathrm{odd,TSK}}^{(3)}$.
\subsection{The nested-split box: a second non-planar square root}
\label{sec:nested-split-box}

\begin{figure}[htbp]
 \centering
 \includegraphics[width=.80\linewidth]{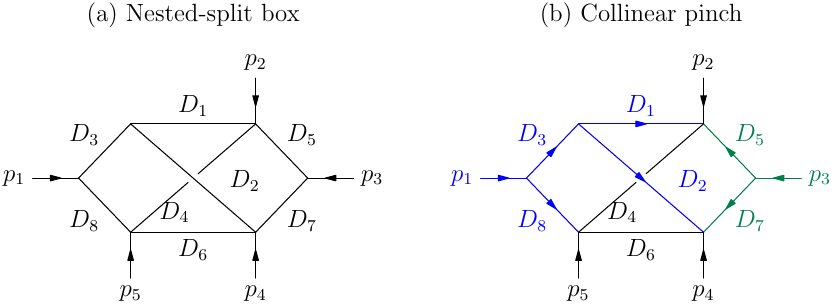}
 \caption{The nested-split box (a) and its leading collinear pinch (b).
 The blue line $D_3$ carries $z p_1$ and splits into $D_1$ and $D_2$,
 carrying $z w p_1$ and
 $z(1-w)p_1$, respectively; $D_8$ carries $(1-z)p_1$. The green lines
 $D_5,D_7$ carry $x p_3,(1-x)p_3$.}
 \label{fig:nsb-pinch}
\end{figure}

The next example \emph{nested-split box} provides another new pentagon square root in a leading infrared pole. As shown in Fig.~\ref{fig:nsb-pinch}, the three split pairs of momenta involve only two
external momenta: $p_1$ splits in two stages (nested-split), while $p_3$ splits once. We write the scalar integral as
\begin{equation}
 I^{\mathrm{NSB}}(\epsilon)=
 \int\prod_{j=1}^3\frac{d^D\ell_j}{i\pi^{D/2}}\,
 \frac{1}{D_1\cdots D_8}
 =\frac{C_{-3}^{\mathrm{NSB}}}{\epsilon^3}+O(\epsilon^{-2}),
 \quad D=4-2\epsilon .
 \label{eq:nsb-parent}
\end{equation}
All external momenta are again incoming and massless, $\sum_{i=1}^5p_i=0$, and
$s_{ij}=(p_i+p_j)^2$.

The leading coefficient is given by
\begin{equation}
 C_{-3}^{\mathrm{NSB}}=-\frac12
 \int_0^1 d x\int_0^1 d z\int_0^1 d w\,
 \frac{1}
 {\bigl(p_2+x p_3+z w p_1\bigr)^2\,
  \bigl(p_4+(1-x)p_3+z(1-w)p_1\bigr)^2}.
 \label{eq:nsb-residue}
\end{equation}
Integrating over $w$ leaves logarithms over a denominator linear in $z$,
apart from an overall factor of $z$. Its value at $z=0$, after removing
that factor, is the following quadratic
\begin{equation}
 q(x)=x s_{23}\bigl[s_{14}+(1-x)s_{13}\bigr]
 +(1-x)s_{34}\bigl[s_{12}+x s_{13}\bigr].
 \label{eq:nsb-boundary-quadratic}
\end{equation}
The new root is $\sqrt{\Delta_{\mathrm{NSB}}}$, where
\begin{equation}
 \Delta_{\mathrm{NSB}}=\operatorname{disc}_x q(x)
 =\bigl[s_{34}(s_{45}-s_{23})-s_{23}(s_{12}+s_{15})\bigr]^2
 -4s_{12}s_{14}s_{23}s_{34}.
 \label{eq:nsb-delta}
\end{equation}

The new root $\sqrt{\Delta_{\mathrm{NSB}}}$
is distinct from the known two-loop and planar three-loop
square root~\cite{Chicherin:2020oor,Chicherin:2025mvc}, and different from the triple-split kite square root, $\sqrt{\Delta_{\mathrm{TSK}}}$.

The method of ref.~\cite{Chestnov:2026mpo} found
$\Delta_{\mathrm{NSB}}$ directly from the eight-propagator graph,
whose Euler characteristic drops from $115$ to $114$ on
$\Delta_{\mathrm{NSB}}=0$. The drop was independently confirmed with
\texttt{PLD.jl}~\cite{Fevola:2023kaw,Fevola:2023fzn} after supplying
the polynomial. The direct \texttt{SOFIA}, \texttt{PLD}, and
\texttt{BaikovLetter} search
did not recover the square root.

The normalized coefficient $-2\sqrt{\Delta_{\mathrm{NSB}}}\,
C_{-3}^{\mathrm{NSB}}$
\footnote{Similarly, the scalar NSB integrand has the leading singularity
proportional to $1/\sqrt{\Delta_{\mathrm{NSB}}}$, verified with
\texttt{DlogBasis}~\cite{Henn:2020lye}.} is a weight-three Goncharov polylogarithm.
The odd letters
\footnote{The three odd letters can also be constructed using {\texttt{Effortless}}~\cite[sec.~3.4]{Matijasic:2024too}  with $\sqrt{\Delta_{\mathrm{NSB}}}$ supplied.
In fact, \texttt{Effortless} returned a fourth independent candidate,
\[
W_{\mathrm{odd},\mathrm{NSB}}^{(4)}
=\frac{s_{23}(s_{12}+s_{15})+s_{34}(s_{15}-s_{14})
        -\sqrt{\Delta_{\mathrm{NSB}}}}
       {s_{23}(s_{12}+s_{15})+s_{34}(s_{15}-s_{14})
        +\sqrt{\Delta_{\mathrm{NSB}}}},
\]
which does not appear in the leading-pole symbol.
}
are given by
\begin{align}
W_{\mathrm{odd},\mathrm{NSB}}^{(1)}
&=\frac{s_{34}(s_{45}-s_{23})-s_{23}(s_{12}+s_{15})
        -\sqrt{\Delta_{\mathrm{NSB}}}}
       {s_{34}(s_{45}-s_{23})-s_{23}(s_{12}+s_{15})
        +\sqrt{\Delta_{\mathrm{NSB}}}},\\[4pt]
W_{\mathrm{odd},\mathrm{NSB}}^{(2)}
&=\frac{(s_{45}-s_{23})
        \bigl[s_{34}(s_{45}-s_{23})-s_{23}(s_{12}+s_{15})\bigr]
        -2s_{12}s_{14}s_{23}-(s_{45}-s_{23})\sqrt{\Delta_{\mathrm{NSB}}}}
       {(s_{45}-s_{23})
        \bigl[s_{34}(s_{45}-s_{23})-s_{23}(s_{12}+s_{15})\bigr]
        -2s_{12}s_{14}s_{23}+(s_{45}-s_{23})\sqrt{\Delta_{\mathrm{NSB}}}},\\[4pt]
W_{\mathrm{odd},\mathrm{NSB}}^{(3)}
&=\frac{s_{34}(s_{45}-s_{23})^2-s_{12}s_{14}s_{23}
        +s_{23}\sqrt{\Delta_5}-s_{45}\sqrt{\Delta_{\mathrm{NSB}}}}
       {s_{34}(s_{45}-s_{23})^2-s_{12}s_{14}s_{23}
        +s_{23}\sqrt{\Delta_5}+s_{45}\sqrt{\Delta_{\mathrm{NSB}}}} .
\end{align}

All three letters invert under
$\sqrt{\Delta_{\mathrm{NSB}}}\to-\sqrt{\Delta_{\mathrm{NSB}}}$
at fixed $\sqrt{\Delta_5}$, and only the third involves the Gram root. 

The symbol of the leading pole of nested-split box is
\begin{equation}
\label{eq:nsb-symbol}
\begin{aligned}
&\left[
  \tfrac12\frac{W_1W_{19}}{W_2W_3}
  \odot\frac{W_4W_{20}}{W_2W_3}
  -2\frac{W_4}{W_2}\otimes\frac{W_{14}}{W_2}
  -2\frac{W_{20}}{W_3}\otimes\frac{W_8}{W_3}
  \right]\otimes W_{\mathrm{odd,NSB}}^{(1)} \\[5pt]
&+\left[
  \frac{W_1W_{19}}{W_2W_3}
  \odot\frac{W_3W_4}{W_2W_{20}}
  -2\frac{W_4}{W_2}\otimes\frac{W_{14}}{W_2}
  +2\frac{W_{20}}{W_3}\otimes\frac{W_8}{W_3}
  \right]\otimes
  \frac{W_{\mathrm{odd,NSB}}^{(2)}}
       {W_{\mathrm{odd,NSB}}^{(1)}} \\[5pt]
&-\tfrac12\left[
  \frac{W_1W_{19}}{W_2W_3}\otimes W_{29}
  +\frac{W_4W_{20}}{W_2W_3}\otimes W_{28}
  \right]\otimes
  \frac{W_{\mathrm{odd,NSB}}^{(1)}
        (W_{\mathrm{odd,NSB}}^{(3)})^2}
       {(W_{\mathrm{odd,NSB}}^{(2)})^2} .
\end{aligned}
\end{equation}

The full GPL expression is supplied
as ancillary file: \texttt{NSB-GPL.m}.
We checked the full GPL against
\texttt{pySecDec}~\cite{Borowka:2017idc} on the original eight-propagator
graph. At $(s_{12},s_{23},s_{34},s_{45},s_{15})=(1,4,5,2,1)$, the GPL expression gives
$C_{-3}^{\mathrm{NSB}}=-0.2115979359$, compared with
$-0.2115979291\pm7.03\times10^{-9}$ from \texttt{pySecDec}.


The two square roots can be written as K\"all\'en functions
\begin{gather}
  \Delta_{\text{NSB}} = \lambda(-s_{15} (s_{23} + s_{34}), s_{12} s_{23}, s_{14} s_{34}), \\
  \Delta_5 = \lambda(s_{15} s_{35}, s_{12} s_{23}, s_{14} s_{34}),
\end{gather}
and can therefore be rationalized via:
\begin{gather}
  \xi \bar{\xi} = -\frac {s_{12} s_{23}}{s_{15} (s_{23} + s_{34})}, \qquad
  (1-\xi)(1-\bar{\xi}) = -\frac {s_{14} s_{34}}{s_{15} (s_{23} + s_{34})}, \\
  \eta \bar{\eta} = \frac {s_{12} s_{23}}{s_{15} s_{35}}, \qquad
  (1-\eta)(1-\bar{\eta}) = \frac {s_{14} s_{34}}{s_{15} s_{35}}.
\end{gather}
These identities imply
\begin{equation}
  \label{eq:xi-eta-relation}
  \frac {(1-\xi)(1-\bar{\xi})}{\xi \bar{\xi}} =
  \frac {(1-\eta)(1-\bar{\eta})}{\eta \bar{\eta}}.
\end{equation}
In order to completely parameterize the kinematics we choose (besides $\xi$, $\bar{\xi}$, $\eta$, $\bar{\eta}$, subject to the relation in eq.~\eqref{eq:xi-eta-relation}) extra variables $\tau$, $\sigma$ so that
\begin{gather}
      s_{23} = \tau \sigma, \qquad s_{34} = (1 - \tau) \sigma, \qquad s_{15} = \frac{A}{\sigma}, \\
    s_{12} = -\frac{A \xi \bar{\xi}}{\tau \sigma}, \qquad s_{14} = -\frac{A (1 - \xi) (1 - \bar{\xi})}{(1 - \tau) \sigma}, \\
    s_{45} = \tau \sigma - \frac{A}{\sigma} + \frac{A (1 - \xi) (1 - \bar{\xi})}{(1 - \tau) \sigma}, \qquad
    s_{35} = -\frac{\sigma \xi \bar{\xi}}{\eta \bar{\eta}}, \\
    s_{13} = \frac{\sigma (\eta - \xi) (\eta - \bar{\xi})}{\eta (1 - \eta)} = \frac{\sigma (\bar{\eta} - \xi) (\bar{\eta} - \bar{\xi})}{\bar{\eta} (1 - \bar{\eta})},
\end{gather}
for
\begin{equation}
    A = \frac{\tau (1 - \tau) \sigma^2 (\eta - \xi) (\eta - \bar{\xi})}{\eta (1 - \eta) (\tau - \xi) (\tau - \bar{\xi})}.
\end{equation}

In terms of these variables we have
\begin{equation}
  W_{\text{odd,NSB}}^{(3)} = \frac{{\left(\eta - \bar{\xi}\right)} {\left(\tau - \xi\right)} \xi}{{\left(\eta - \xi\right)} {\left(\tau - \bar{\xi}\right)} \bar{\xi}}.
\end{equation}
Apart from monomials, the symbol letters are drawn from the following alphabet:
\begin{gather}
      1 - \xi, \quad 1 - \bar{\xi}, \quad \tau - \xi, \quad \tau - \bar{\xi}, \quad \tau - \xi \bar{\xi}, \quad (1 - \xi) (1 - \bar{\xi}) - (1 - \tau), \\
    1 - \eta,\quad 1 - \bar{\eta}, \quad \eta - \xi, \quad \eta - \bar{\xi}, \quad \eta \tau - \xi \bar{\xi}, \quad \bar{\eta} \tau - \xi \bar{\xi}, \\
    \eta \tau - \eta (\xi + \bar{\xi}) + \xi \bar{\xi}, \quad \bar{\eta} \tau - \bar{\eta} (\xi + \bar{\xi}) + \xi \bar{\xi}, \quad \xi \bar{\xi} - \tau \eta \bar{\eta}, \quad (1 - \tau) \eta \bar{\eta} - \xi \bar{\xi}.
\end{gather}

\section{General Properties of Residues}
\label{sec:general-properties}

In this section we briefly review some basics of multivariate residue theory.  A good source for this material is the book by Griffiths and Harris (see ref.~\cite{griffiths1978principles}).

Multivariate residues can be defined in several ways.  Suppose we have $n$ holomorphic functions $f_1, \dotsc, f_n \colon \mathbb{C}^n \to \mathbb{C}$ such that $0 \in \mathbb{C}^n$ is an isolated solution of $f_1(z) = \dotso = f_n(z) = 0$.  Next, consider a contour defined by
\begin{equation}
  \Gamma = \{z \in \mathbb{C}^n \mid \lvert f_1(z)\rvert = \dotso = \lvert f_n(z)\rvert = \epsilon\}
\end{equation}
and oriented by $d \arg f_1(z) \wedge \cdots \wedge d \arg f_n(z) > 0$.  Then, given
\begin{equation}
  \omega(z) = \frac {h(z) d z_1 \wedge \cdots \wedge d z_n}{f_1(z) \cdots f_n(z)},
\end{equation}
where $h$ is a holomorphic function in a neighborhood of $z = 0$, we set
\begin{equation}
  \operatorname{Res}_{z = 0} \omega(z) = \frac 1 {(2 \pi i)^n} \int_\Gamma \omega.
\end{equation}
Here the answer may depend on $\epsilon$, but we understand the right hand side in a limit $\epsilon \to 0$.  Equivalently, we take $\epsilon$ small enough so that $\Gamma$ ``contains'', in a sense that can be made precise, only the $z = 0$ singularity.

One can show that if $\left.\det \frac {\partial (f_1, \dotsc, f_n)}{\partial (z_1, \dotsc, z_n)}\right\rvert_{z = 0} \neq 0$, then
\begin{equation}
  \label{eq:residue-nondegenerate}
  \operatorname{Res}_{z = 0} \omega(z) = \frac {h(0)}{\left.\det \frac {\partial (f_1, \dotsc, f_n)}{\partial (z_1, \dotsc, z_n)}\right\rvert_{z = 0}}.
\end{equation}

We have the following important property of residues, called \emph{transformation law}.  Suppose that we have a second set of $n$ functions $g_1, \dotsc, g_n \colon \mathbb{C}^n \to \mathbb{C}^n$ such that the functions $g$ also have an isolated zero at $z = 0$ and suppose that we have in a neighborhood of $z = 0$
\begin{equation}
  g_i(z) = \sum_{j = 1}^n a_{i j}(z) f_j(z),
\end{equation}
for $i = 1, \dotsc, n$, where the coefficients $a_{i j}(z)$ are holomorphic, then
\begin{equation}
  \operatorname{Res}_{z = 0} \frac {h(z) d z_1 \wedge \cdots \wedge d z_n}{f_1 \cdots f_n} = \operatorname{Res}_{z = 0} \frac {h(z) (\det a) d z_1 \wedge \cdots \wedge d z_n}{g_1 \cdots g_n}.
\end{equation}

This allows us to introduce an \emph{algebraic} definition of the residue, which makes no reference to contours and integrals.  This definition makes it obvious that the residue of an algebraic differential form is algebraic, a fact which is obscure in the \emph{analytic} definition of the residue.

First, we need the following result.  If $f_1, \dotsc, f_n$, are \emph{polynomial} functions which have an isolated zero at $z = 0$, then, there exist $p_1, \dotsc, p_n$ positive integers such that
\begin{equation}
  z_i^{p_i} = \sum_{j = 1}^n a_{i j}(z) f_j(z),
\end{equation}
for $i = 1, \dotsc, n$ for holomorphic\footnote{See ref.~\cite{tajima2011} for an effective method of computing the functions $a_{i j}$.  In this reference it is shown that the functions $a_{i j}$ can be taken to be rational in $z$.} functions $a_{i j}$ in a neighborhood of $z = 0$.  Then, using the transformation law described above, we have that
\begin{multline}
  \operatorname{Res}_{z = 0} \frac {h(z) d z_1 \wedge \cdots \wedge d z_n}{f_1 \cdots f_n} =
  \operatorname{Res}_{z = 0} \frac {h(z) (\det a) d z_1 \wedge \cdots \wedge d z_n}{z_1^{p_1} \cdots z_n^{p_n}} = \\
  \operatorname{Coeff}(h(z) \det a, z_1^{p_1 - 1} \cdots z_n^{p_n - 1}).
\end{multline}

Remark: as defined above, the integers $p_k$ are not uniquely determined (and the residue is independent on this choice, as can be seen from the above formula).  However, there is no benefit in working with higher powers than necessary so one can restrict to the case of the minimal exponents $p_k$.

The functions $a_{i j}$ are not uniquely determined either.  For example, given one solution $a_{i j}$, one can obtain another solution making a transformation $a_{i j} \to a_{i j} - f_k$ and $a_{i k} \to a_{i k} + f_j$ for any triplet $(i, j, k)$.  One can show that the residue does not depend on the choice of $a_{i j}$ either.

For the Landshoff diagram, we have, after taking the bubble residues in the three independent momenta, the following differential form:
\begin{multline}
  \omega = \frac {d z_1 d z_2 d z_3}{(z_1 p_1 + z_2 p_2 + z_3 p_3)^2 (\bar{z}_1 p_1 + \bar{z}_2 p_2 + \bar{z}_3 p_3)^2} =\\
  \frac {d z_1 d z_2 d z_3}{(s_{12} z_1 z_2 + z_1 z_3 s_{13} + z_2 z_3 s_{23})(\bar{z}_1 \bar{z}_2 s_{12} + \bar{z}_1 \bar{z}_3 s_{13} + \bar{z}_2 \bar{z}_3 s_{23})} ,
\end{multline}
where $\bar{z}_i = 1 - z_i$ and $s_{12} + s_{13} + s_{23} = 0$.  We take
\begin{gather}
  f_1 = z_1 z_2 s_{12} + z_1 z_3 s_{13} + z_2 z_3 s_{23}, \\
  f_2 = \bar{z}_1 \bar{z}_2 s_{12} + \bar{z}_1 \bar{z}_3 s_{13} + \bar{z}_2 \bar{z}_3 s_{23}.
\end{gather}
The ideal $I = (f_1, f_2)$ is primary, but not prime.  Its radical is $\sqrt{I} = (z_2 - z_1, z_3 - z_1)$ and corresponds to the solution of the Landau equations for this diagram.

We have $(z_1 - z_2)^2 \in I$ and $(z_1 - z_3)^2 \in I$ with the decomposition in terms of generators of $I$ given by:
\begin{gather}
  (z_1 - z_2)^2 = - \Bigl(\frac {z_1}{s_{23}} + \frac {z_2}{s_{13}} + \frac {s_{12}}{s_{13} s_{23}}\Bigr) f_1 + \Bigl(\frac {z_1}{s_{23}} + \frac {z_2}{s_{13}}\Bigr) f_2, \\
  (z_1 - z_3)^2 = - \Bigl(\frac {z_1}{s_{23}} + \frac {z_3}{s_{12}} + \frac {s_{13}}{s_{12} s_{23}}\Bigr) f_1 + \Bigl(\frac {z_1}{s_{23}} + \frac {z_3}{s_{12}}\Bigr) f_2.
\end{gather}

We have
\begin{equation}
  \det
  \begin{pmatrix}
    -\frac {z_1}{s_{23}} - \frac {z_2}{s_{13}} - \frac {s_{12}}{s_{13} s_{23}} & \frac {z_1}{s_{23}} + \frac {z_2}{s_{13}} \\
    -\frac {z_1}{s_{23}} - \frac {z_3}{s_{12}} - \frac {s_{13}}{s_{12} s_{23}} & \frac {z_1}{s_{23}} + \frac {z_3}{s_{12}}
  \end{pmatrix} =
  -\frac 1 {s_{12} s_{13} s_{23}} (s_{12} (z_3 - z_1) - s_{13} (z_2 - z_1)).
\end{equation}
By the transformation property, we have
\begin{equation}
  \operatorname{res}_{z_2 = z_1, z_3 = z_1} \omega =
  \frac {-d z_1}{s_{12} s_{13} s_{23}} \operatorname{res}_{z_2 = z_1, z_3 = z_1} \frac {(s_{12} (z_3 - z_1) - s_{13} (z_2 - z_1)) d z_2 d z_3}{(z_2 - z_1)^2 (z_3 - z_1)^2} = 0,
\end{equation}
since there is no $(z_2 - z_1) (z_3 - z_1)$ term in the numerator.

The leading divergence of this integral can be extracted from ref.~\cite[eq.~5.24]{Gardi:2024axt}.  It occurs at order $\epsilon^{-4}$ and has weight one, which is to be compared to weight six, the expected maximal weight at three loops.

\section*{Acknowledgments}

We thank
Giulio Gambuti,
Johannes Henn,
Jungwon Lim,
Elia Mazzucchelli,
Prashanth Raman,
Radu Roiban,
Lorenzo Tancredi,
Jaroslav Trnka, Chen-Yu Wang, and Yongqun Xu 
for stimulating discussions.
We also thank Dimitri Corradini for initial collaboration and for many discussions on the topics in this paper.
This project was supported by the European Research Council (ERC) under the European Union’s Horizon Europe research and innovation programme (grant agreement No.~101118787, UNIVERSE+). Views and opinions expressed are however those of the authors only and do not necessarily reflect those of the European Union or the European Research Council Executive Agency. Neither the European Union nor the granting authority can be held responsible for them. S-Q.Z.~is supported by the U.S. Department of Energy (DOE) under award number~DE-SC00019066.

We delegated some menial jobs such as searching for references, touching up figures, writing computer code to perform various checks and exploring examples to include to Claude (Opus 5.5 Medium) and Chat GPT-6 Astra + 6.1 Sol.  All analytic computations were done \emph{\`a l'ancienne} and all underlying ideas were human-generated.  The paper is entirely human-written (the only en-dashes are in Bloch--Wigner).
\appendix
\section{Triple splitting in three dimensions}
\label{app:3D-tardigrade}

\begin{figure}
  \centering
  \includegraphics{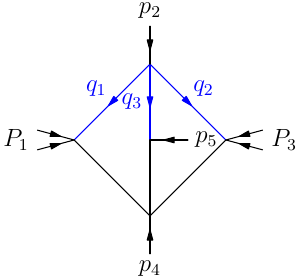}
  \caption{A $p_2$ triple-collinear pinch. The blue lines carry $q_1=z p_2$, $q_2=w p_2$, and $q_3=(1-z-w)p_2$, with $z,w>0$ and $z+w<1$.}
  \label{fig:tardigrade-p2-triple-splitting}
\end{figure}

In this section we show that the two-mass integral in fig.~\ref{fig:non-planar}, which has elliptic leading pole in $D=4-2\epsilon$, has a very different behavior when expanded around $D=3$.
In three dimensions, the coefficient of leading $\epsilon^{-1}$ pole is given by a triple-splitting of $p_2$ and $p_4$ (see fig.~\ref{fig:tardigrade-p2-triple-splitting} for the $p_2$ case).

Taking the residue in the triple splitting of $p_2$, the remaining three propagators of the integral yield a contribution
\begin{multline} \label{eq:p2_split}
  \frac 1 {(P_1 + z p_2)^2 (p_5 + (1 - z - w) p_2)^2 (P_3 + w p_2)^2} =
  \frac 1 {(P_1^2 + 2 z p_2 \cdot P_1) (1 - z - w) s_{25} (P_3^2 + 2 w p_2 \cdot P_3)}.
\end{multline}
There is a further factor from taking the residue that localizes to the triple collinear permanent pinch, which contributes $\frac {d z d w}{\sqrt{z w (1 - z - w)}}$.  If we integrate this along the permanent pinch domain, we obtain an integral of the form
\begin{equation}
  \int_0^1 d z \int_0^{1-z} d w \frac 1 {\sqrt{z w} (a + z) (b + w) (1 - z - w)^{3/2}}.
\end{equation}

This integral is divergent when $w \to 1 - z$.  This corresponds to the middle momentum becoming soft in which case another propagator is on shell and we have an intersection with the on-shell space of the permanent pinch resulting from the splitting of momentum $p_5$.

In order to eliminate this divergence we could make the momentum $p_5$ massive.  In that case, we obtain an integral of type
\begin{equation}
  I(a, b, c) = \int_0^1 d z \int_0^{1-z} d w \frac 1 {\sqrt{z} \sqrt{w} \sqrt{1 - z - w} (a + z) (b + w) (c + 1 - z - w)}.
\end{equation}
This integral is elementary:
\begin{equation}
  I(a, b, c) = \frac {2 \pi}{1 + a + b + c} \Bigl(\frac {\arctan \frac {\sqrt{1 + a + b}}{\sqrt{a} \sqrt{b}}}{\sqrt{a} \sqrt{b} \sqrt{1 + a + b}} + \text{cycle $(a, b, c)$}\Bigr).
\end{equation}
Expanding at small positive $c$, we find
\begin{align}
I(a,b,c)
={}&
\frac{\pi^2}{(1+a+b)\sqrt{c}}
\left[
\frac{1}{\sqrt{a(1+a)}}+\frac{1}{\sqrt{b(1+b)}}
\right]
+I_0(a,b)+O(\sqrt{c}),\\
\text{where} \quad I_0(a,b)
={}&
\frac{2\pi}{1+a+b}
\left[
\frac{\arctan\!\left(\dfrac{\sqrt{1+a+b}}{\sqrt{a}\sqrt{b}}\right)}
     {\sqrt{a}\sqrt{b}\sqrt{1+a+b}}
-\frac{1}{1+a}-\frac{1}{1+b}
\right].
\end{align}
For the $p_2$ splitting, from eq.~\eqref{eq:p2_split}, we identify
\begin{equation}
    a = \frac{P_1^2}{2p_2\cdot P_1}
      = \frac{P_1^2}{s_{12}-P_1^2},
    \qquad
    b = \frac{P_3^2}{2p_2\cdot P_3}
      = \frac{P_3^2}{s_{23}-P_3^2}.
\end{equation}
Similarly, for the $p_4$ splitting, we replace $s_{12}\to s_{14}$ and
$s_{23}\to s_{34}$, and we obtain
\begin{equation}
C_{-1}
=\frac12\sum_{j\in\{2,4\}}
\frac{
 I_0\!\left(
 \dfrac{P_1^2}{s_{1j}-P_1^2},
 \dfrac{P_3^2}{s_{3j}-P_3^2}
 \right)
}{
 s_{j5}(s_{1j}-P_1^2)(s_{3j}-P_3^2)
}.
\end{equation}
Here $s_{ij}=(p_i+p_j)^2$, with $p_1=P_1$ and $p_3=P_3$. So the result is an elementary transcendental function (not elliptic as the 4D case).  We have checked it numerically against the integration results from \texttt{pySecDec}.  

\bibliographystyle{jhep}
\bibliography{locally-finite}

\end{document}